\documentclass[11pt]{article}
\usepackage[T1]{fontenc}
\usepackage{vasilis}
\usepackage{enumitem,array,longtable}
\hypersetup{
  colorlinks=true,
  linkcolor=blue,
  citecolor=blue,
  urlcolor=black,
  pdftitle={Inapproximability of Distance and Diameter for Perfect Matching Polytopes},
  pdfauthor={Vasilis Livanos and Corinna Ma}
}
\setlist{itemsep=3pt,topsep=4pt}

\title{\bfseries Inapproximability of Distance and Diameter\\
for Perfect Matching Polytopes}
\author{
Vasilis Livanos
\thanks{Department of Computer Science, University of Southern California, Los Angeles, USA {\tt (vas.livanos@gmail.com)}.}
\and
Corinna Ma
\thanks{Department of Industrial \& Systems Engineering, University of Southern California, Los Angeles, USA {\tt (yuxinma@usc.edu)}.}
}
\date{}
\begin{document}
\maketitle

\begin{abstract}
We study the problem of approximating the combinatorial distance and diameter of a bipartite perfect matching polytope of a given $N$-vertex graph $G$, where a single polytope edge corresponds to an alternating cycle in $G$. Given two perfect matchings $M, M'$ of $G$, we show that, assuming $\mathrm{P} \neq \mathrm{NP}$, there is no deterministic polynomial-time algorithm achieving a $\operatorname{O}\left(N^{1-\eps}\right)$-approximation to the combinatorial distance of $M$ and $M'$, for any $0 < \eps < 1$ and sufficiently large $N$. For the diameter of the bipartite perfect matching polytope, we resolve a question by Wulf, showing that no polynomial-time constant-factor approximation algorithm exists, under the same assumption. Both results hold even for graphs of maximum degree at most three and extend to randomized polynomial-time algorithms under the assumption that $\mathrm{NP} \nsubseteq \mathrm{BPP}$.
\end{abstract}

\section{Introduction}
\label{sec:introduction}

The \emph{combinatorial distance} between two vertices of a polytope is the length of a shortest path connecting them along the edges of the polytope. This distance, together with its maximum over all pairs of vertices, known as the \emph{diameter} of the polytope, plays a central role in combinatorial optimization. For many polytopes arising in combinatorial optimization, each step along such a path corresponds to an elementary exchange between feasible solutions. Determining the distance between two given solutions and the diameter of the polytope are key questions in polyhedral optimization and play an important role in understanding the complexity of algorithms such as the simplex algorithm for linear programming. For these reasons, these questions have been studied extensively for many polytopes such as matroids \cite{arbelaez-mehta-osullivan-quesada-2018-constraint-based-parallel-local,clausen-hansen-1980-finding-k-edge-disjoint,edmonds-1965-lehmans-switching-game-theorem,goswami-livanos-manurangsi-merino-park-srinivasan-2027-power-sampling-finding-far,hanaka-kobayashi-kurita-otachi-2021-finding-diverse-trees-paths,roskind-tarjan-1985-note-finding-minimum-cost}, Hamiltonian cycles \cite{krarup-1975-peripatetic-salesman-some-related,rispoli-cosares-1998-bound-4-diameter-symmetric-traveling}, matchings \cite{sanita-2018-diameter-fractional-matching-polytope,wulf-2025-computing-polytope-diameter-even} and general polytopes in $\R^d$ \cite{frieze-teng-1994-complexity-computing-diameter-polytope}, among others.

For instance, consider two spanning trees $T$ and $T'$ of a graph. We can add any edge of $T'\setminus T$ to $T$ and delete an edge outside $T'$ from the resulting cycle. Repeating this procedure gives a shortest path of length $|T \setminus T'|$ in the spanning tree polytope, since each exchange deletes exactly one edge of $T$ and adds in exactly an edge of $T'$. More generally, by basis exchange, any two bases $B,B'$ of a matroid are exactly $|B \setminus B'|$ steps apart in its base polytope. Therefore, the diameter $\max_{B, B'} |B \setminus B'|$ of a matroid base polytope can be computed in polynomial time via matroid intersection applied to the matroid and its dual, a result that utilizes the strong exchange properties of matroids.

Given the above, it is natural to ask how hard it is to compute the distance and diameter for more general polytopes, like the matroid intersection polytope. In this paper, we study a particularly simple instance of this problem: \emph{perfect matchings in bipartite graphs}. This is a special case of the question for matroid intersection polytopes since, for a bipartite graph $G=(L, R; E)$, selecting a perfect matching can be viewed as selecting a common basis in the two partition matroids induced by the vertices of $L$ and $R$, respectively \cite{aichholzer-cardinal-huynh-knauer-mutze-steiner-vogtenhuber-2021-flip-distances-between-graph}.

The vertices of the perfect matching polytope $\cP(G)$ are the incidence vectors of the perfect matchings of $G$. Chv\'atal~\cite{chvatal-1975-certain-polytopes-associated-graphs} showed that two distinct matchings are adjacent in the matching polytope if and only if their symmetric difference forms a connected subgraph. Since $\cP(G)$ is a face of the matching polytope and the symmetric difference of two perfect matchings is a disjoint union of alternating cycles, Chv\'atal's result implies that two distinct perfect matchings $M$ and $M'$ are adjacent in $\cP(G)$ if and only if $M \triangle M'$ consists of a single cycle. Exchanging the edges of $M$ on this cycle for those of $M'$ is called a \emph{flip}. We use $d_G(M, M')$ to denote the minimum number of cycle flips needed to transform a perfect matching $M$ into another perfect matching $M'$, and $D(G) = \max_{M,M'} d_G(M, M')$ to denote the diameter of $\cP(G)$. We also use $N = |L| + |R|$ to denote the number of vertices of the \emph{input graph} $G$, whose perfect-matching polytope may have exponentially many vertices.

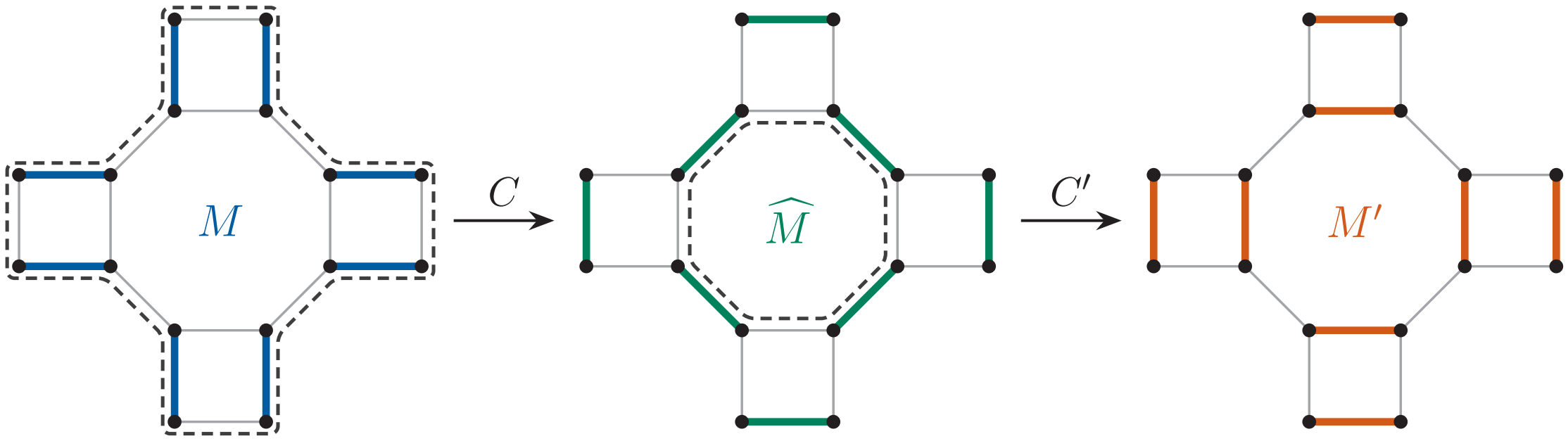
\begin{figure}[!htb]
\centering
\definecolor{firstMatching}{cmyk}{1,.59,0,.12}
\definecolor{middleMatching}{cmyk}{.97,0,.72,.29}
\definecolor{lastMatching}{cmyk}{0,.75,1,.14}
\begin{tikzpicture}[
    x=.86cm,y=.86cm,
    unused/.style={draw=black!42,line width=.65pt},
    matched/.style={draw=#1,line width=2pt},
    cycle trace/.style={draw=black!90,line width=.95pt,rounded corners=2pt,
                        dash pattern=on 3pt off 1.9pt},
    flip/.style={-{Stealth[length=2.4mm]},line width=.75pt},
    name/.style={font=\large}
]
\def\traceGap{.13}
\pgfmathsetmacro{\cornerShift}{(sqrt(2)-1)*\traceGap}
\def\squareRing{%
  \foreach \turn in {0,90,180,270}
    \draw[rotate=\turn,link edge] (.5,1.2) -- (1.2,.5);
  \foreach \turn in {0,90,180,270}{
    \begin{scope}[rotate=\turn]
      \draw[inner side] (-.5,1.2) -- (.5,1.2);
      \draw[outer side] (-.5,2.2) -- (.5,2.2);
      \foreach \x in {-.5,.5}{
        \draw[radial side] (\x,1.2) -- (\x,2.2);
        \fill (\x,1.2) circle (1.85pt) (\x,2.2) circle (1.85pt);
      }
    \end{scope}
  }
}
\begin{scope}[
    radial side/.style={matched=firstMatching},
    outer side/.style={unused},
    inner side/.style={unused},link edge/.style={unused}]
  \squareRing
  \draw[cycle trace] (0,2.2+\traceGap)
    \foreach \turn in {0,-90,-180,-270}{
      -- ([rotate=\turn].5+\traceGap,2.2+\traceGap)
      -- ([rotate=\turn].5+\traceGap,1.2+\cornerShift)
      -- ([rotate=\turn]1.2+\cornerShift,.5+\traceGap)
      -- ([rotate=\turn]2.2+\traceGap,.5+\traceGap)
    } -- cycle;
  \node[name,text=firstMatching] at (0,0) {$M$};
\end{scope}
\draw[flip] (2.55,0) -- node[above] {$C$} (3.65,0);
\begin{scope}[shift={(6.2,0)},
    radial side/.style={unused},outer side/.style={matched=middleMatching},
    inner side/.style={unused},
    link edge/.style={matched=middleMatching}]
  \squareRing
  \draw[cycle trace] (0,1.2-\traceGap)
    \foreach \turn in {0,-90,-180,-270}{
      -- ([rotate=\turn].5-\cornerShift,1.2-\traceGap)
      -- ([rotate=\turn]1.2-\traceGap,.5-\cornerShift)
    } -- cycle;
  \node[name,text=middleMatching] at (0,0) {$\widehat{M}$};
\end{scope}
\draw[flip] (8.75,0) -- node[above] {$C'$} (9.85,0);
\begin{scope}[shift={(12.4,0)},
    radial side/.style={unused},link edge/.style={unused},
    inner side/.style={matched=lastMatching},outer side/.style={matched=lastMatching}]
  \squareRing
  \node[name,text=lastMatching] at (0,0) {$M'$};
\end{scope}
\end{tikzpicture}
\caption{The colored edges form the indicated perfect matchings.
Flipping the $k$ disjoint squares of $M\triangle M'$ one at a time takes $k$ steps ($k=4$ here).
Using the edges linking consecutive squares, we can get from $M$ to $M'$ in just two flips, first along the dashed outer cycle $C=M\triangle \widehat{M}$ and then along the dashed inner cycle $C'=\widehat{M}\triangle M'$.}
\label{fig:squares}
\end{figure}

Given $M$ and $M'$, we can always get from one to the other by flipping the cycles of $M \triangle M'$ one at a time. These cycles are vertex-disjoint and each has length at least four, and so we obtain a path between $M$ and $M'$ of length at most $N/4$, using only edges of $M \cup M'$, as in the case of spanning trees. As it turns out, the actual distance between two perfect matchings could be substantially shorter, by making use of other edges of $G$, as shown by Cardinal and Steiner \cite{cardinal-steiner-2025-inapproximability-shortest-paths-perfect}. Consider the example in Figure~\ref{fig:squares}. In this graph, the number of cycle flips from $M$ to $M'$ can be arbitrarily large, even when $d_G(M, M') = 2$, via the cycles $C$ and $C'$.

Can we efficiently recognize when two given perfect matchings are at a small distance (e.g. two)? For outerplanar graphs, Ito, Kakimura, Kamiyama, Kobayashi, and Okamoto~\cite{ito-kakimura-kamiyama-kobayashi-okamoto-2022-shortest-reconfiguration-perfect-matchings} gave a polynomial-time algorithm that finds a shortest sequence of flips. They also showed that deciding whether $d_G(M, M') \leq 2$ is $\mathrm{NP}$-hard even for bipartite graphs of maximum degree three, which, as a corollary, rules out a $(3/2-\eps)$-approximation algorithm\footnote{Unless otherwise specified, we consider \emph{one-sided} approximations. For $\rho\geq 1$, a one-sided $\rho$-approximation to $x$ returns either an upper estimate $x\leq\widehat{x}\leq\rho x$ or a lower estimate $x/\rho\leq\widehat{x}\leq x$, with the side fixed in advance. A two-sided $\rho$-approximation requires $x/\rho\leq\widehat{x}\leq\rho x$.} for the distance, for any $\eps > 0$, assuming $\mathrm{P} \neq \mathrm{NP}$. Independently, Aichholzer, Cardinal, Huynh, Knauer, M\"utze, Steiner, and Vogtenhuber~\cite{aichholzer-cardinal-huynh-knauer-mutze-steiner-vogtenhuber-2021-flip-distances-between-graph} proved that this decision problem is $\mathrm{NP}$-complete even under the additional restrictions of planarity and $2$-connectivity. Nevertheless, Ito, Kakimura, Kamiyama, Kobayashi, and Okamoto conjectured that one could obtain a constant-factor approximation for the distance between two given perfect matchings in polynomial time.

Subsequently, Cardinal and Steiner~\cite{cardinal-steiner-2025-inapproximability-shortest-paths-perfect} refuted this conjecture under $\mathrm{P} \neq \mathrm{NP}$. Specifically, for any fixed integer $k \geq 2$, they showed that no polynomial-time algorithm can always find a path between $M$ and $M'$ of length at most $k$ when promised that $d_G(M,M') = 2$, even for bipartite graphs of maximum degree three. Assuming the (now disproven) Exponential Time Hypothesis (ETH), they extended this hardness result, showing that no $\ltlo{\frac{\log{N}}{\log\log{N}}}$-approximation is possible.

These results left open the possibility of an $\bigO{\log N}$-approximation and potentially, in light of the recent refutation of ETH~\cite{anthropic-2026-subexponential-time-algorithm-3-sat,openai-2026-exponential-time-hypothesis-false}, an even better guarantee. This motivates the first question we study in this paper.

\begin{center}
\itshape
Question~1. Assuming $\mathrm{P} \neq \mathrm{NP}$, can we improve on the elementary $\bigO{N}$-approximation and approximate $d_G(M, M')$ to within a factor of $\bigO{N^{1 - \eps}}$ in polynomial time for some fixed $0 < \eps < 1$?
\end{center}

Next, we consider the problem of computing the diameter of $\cP(G)$ for a given graph $G$. The complexity of computing the diameter of a polytope given by linear inequalities has been heavily studied, ever since the seminal work of Frieze and Teng \cite{frieze-teng-1994-complexity-computing-diameter-polytope} who proved that it is (weakly) $\mathrm{NP}$-hard. Sanit\`{a} \cite{sanita-2018-diameter-fractional-matching-polytope} strengthened this to strong $\mathrm{NP}$-hardness for fractional matching polytopes, and N\"{o}bel and Steiner \cite{nobel-steiner-2026-complexity-polytope-diameters-perfect} proved that computing the diameter of perfect-matching polytopes of bipartite graphs is $\mathrm{NP}$-hard. More recently, Wulf \cite{wulf-2025-computing-polytope-diameter-even} settled a question of Frieze and Teng by showing that deciding whether $D(G) \leq t$ is $\Pi_2^p$-hard\footnote{Informally, the class $\Pi_2^p$ contains all problems of the form: given an input $x$, does every string $y$ of length $p(|x|)$ admit a string $z$ of length $q(|x|)$ such that $R(x,y,z)$ holds? The functions $p$ and $q$ are polynomials and $R$ is a polynomial-time predicate. For instance, here $x = (G, t)$ and $y = (M, M')$ encodes a pair of edge sets. The predicate $R(x,y,z)$ is true if and only if either $M$ or $M'$ is not a perfect matching, or $z$ encodes a sequence of at most $t$ alternating-cycle flips transforming $M$ into $M'$. Thus, deciding whether or not $D(G) \leq t$ lies in $\Pi_2^p$.}, and thus outside $\mathrm{NP}$, unless the polynomial hierarchy collapses. He also proved that approximating $D(G)$ to within a factor of $1 + \eps$ is $\mathrm{NP}$-hard for some constant $\eps > 0$. In principle, this leaves open the possibility for a constant-approximation of the diameter of $\cP(G)$, a question stated explicitly by Wulf \cite{wulf-2025-computing-polytope-diameter-even}. Indeed, by the triangle inequality, for any perfect matching $M$ we have
\[
    \frac{D(G)}{2} \leq \max_{M' \in \cM(G)} d_G(M, M') \leq D(G),
\]
where $\cM(G)$ denotes the set of all perfect matchings of $G$. Thus, if the $1$-skeleton of $\cP(G)$ were given explicitly, a $2$-approximation would easily follow by computing the middle term via, for example, a simple breadth-first search. However, when only $G$ is given, the problem becomes significantly more difficult due to the fact that $|\cM(G)|$ may be exponentially large. This motivates the second question we study in this paper.

\begin{center}
\itshape
Question~2. Does $D(G)$ admit a polynomial-time constant-factor approximation for every graph $G$ with a perfect matching?
\end{center}

\subsection{Our Contributions}

We answer both questions in the negative assuming $\mathrm{P} \neq \mathrm{NP}$, even for bipartite graphs of maximum degree three. Our first result shows that the elementary algorithm of flipping the cycles of $M \triangle M'$ is optimal, up to sub-polynomial factors.

\begin{theorem}\label{thm:main-distance}
For every $C > 0$ and $\eps \in (0, 1)$, unless $\mathrm{P}=\mathrm{NP}$, no deterministic polynomial-time algorithm returns a $C N^{1 - \eps}$-approximation to the distance between two given perfect matchings of every $N$-vertex bipartite graph $G$, for sufficiently large $N$, even when $G$ has maximum degree three.
\end{theorem}

In particular, we show that it is $\mathrm{NP}$-hard to distinguish between $d_G(M, M') = 2$ and $d_G(M, M') > 2 C N^{1 - \eps}$.

For our second result, we resolve the question of Wulf \cite{wulf-2025-computing-polytope-diameter-even} on the approximability of the diameter of the perfect matching polytope, by ruling out any constant-factor approximation for bipartite perfect-matching polytopes.

\begin{theorem}\label{thm:main-diameter}
For every $C \geq 1$, unless $\mathrm{P}=\mathrm{NP}$, no deterministic polynomial-time algorithm returns a $C$-approximation to $D(G)$ for every bipartite graph $G$, even when $G$ has maximum degree three.
\end{theorem}

In fact, under the stronger assumption that $\mathrm{NP}\nsubseteq\mathrm{BPP}$, both our hardness results hold for randomized algorithms as well. Indeed, in each of the reductions in Sections~\ref{sec:distance} and~\ref{sec:diameter}, a single estimate within the stated approximation factor suffices to decide whether the input $3$SAT formula is satisfiable. Since both reductions are deterministic, either algorithm would decide $3$SAT in polynomial time with error probability at most $1/3$, implying $\mathrm{NP}\subseteq\mathrm{BPP}$.

\begin{corollary}\label{cor:randomized}
For every fixed $C>0$ and $0<\eps<1$, unless $\mathrm{NP} \subseteq \mathrm{BPP}$, no randomized polynomial-time algorithm returns a $C N^{1-\eps}$-approximation to the distance between two given perfect matchings of every $N$-vertex bipartite graph $G$ with probability at least $2/3$, for sufficiently large $N$, even when $G$ has maximum degree three. on every sufficiently large input.

Similarly, for every $C \geq 1$, unless $\mathrm{NP} \subseteq \mathrm{BPP}$, no randomized polynomial-time algorithm returns a $C$-approximation to $D(G)$  with probability at least $2/3$ for every bipartite graph $G$, even when $G$ has maximum degree three.
\end{corollary}

Moreover, since a two-sided $\rho$-approximation implies a one-sided $\rho^2$-approximation, our hardness results extend to two-sided estimates with the square root of the stated factor. Indeed, squaring the first approximation factor gives $C^2N^{1-2\eps}$, which is ruled out by Theorem~\ref{thm:main-distance}, while the square of any constant is still a constant, so Theorem~\ref{thm:main-diameter} applies to the diameter. This implies the following corollary for two-sided approximations.

\begin{corollary}\label{cor:two-sided}
For every $C > 0$ and $\eps \in (0, 1/2)$, unless $\mathrm{P}=\mathrm{NP}$, there is no polynomial-time two-sided $C N^{1/2-\eps}$-approximation for $d_G(M,M')$. Moreover, there is no polynomial-time two-sided constant-factor approximation for $D(G)$. Both statements hold even for bipartite graphs of maximum degree three.
\end{corollary}

We remark that the $\sqrt{N}$ bound for the distance is tight up to sub-polynomial factors since, for $M\neq M'$, we have $1\leq d_G(M,M')\leq N/4$, so simply returning the geometric mean $\sqrt{N}/2$ of the two bounds if $M \neq M'$ gives a two-sided $\sqrt{N}/2$-approximation.

Theorem~\ref{thm:main-diameter} also has implications for the \emph{circuit diameter}. Consider the standard description of $\cP(G)$ for a bipartite graph $G$, given by $x_e\geq 0$ for every edge $e$ and $\sum_{e\ni v}x_e=1$ for every vertex $v$. A direction $g\in\R^E\setminus\{0\}$ preserves the degree equations if $\sum_{e\ni v}g_e=0$ for every vertex $v$. We call such a direction a \emph{circuit direction} if its support $\{e\in E:g_e\neq 0\}$ is minimal under inclusion among all directions preserving the degree equations. A \emph{circuit step} from a point $x$ of $\cP(G)$ moves as far as possible along a feasible circuit direction while remaining in $\cP(G)$. The circuit diameter is the maximum, over all ordered pairs $(v_1, v_2)$ of vertices of $\cP(G)$, of the minimum number of circuit steps needed to get from $v_1$ to $v_2$.

Wulf \cite{wulf-2025-computing-polytope-diameter-even} showed that deciding whether the circuit diameter of $\cP(G)$ is at most $t$ is $\Pi_2^p$-complete and that approximating it to within a factor of $1+\eps$ is $\mathrm{NP}$-hard for some constant $\eps>0$. He also asked whether the circuit diameter of a polytope admits a constant-factor approximation. Theorem~\ref{thm:main-diameter} also answers this question in the negative, assuming $\mathrm{P} \neq \mathrm{NP}$.

\begin{corollary}\label{cor:circuit-diameter}
For every $C\geq 1$, it is $\mathrm{NP}$-hard to approximate the circuit diameter of $\cP(G)$ to within a factor of $C$, even for bipartite graphs of maximum degree three.
\end{corollary}

Indeed, for the above description of $\cP(G)$, a circuit step from a vertex is precisely an alternating-cycle flip~\cite{cardinal-steiner-2025-inapproximability-shortest-paths-perfect,nobel-steiner-2026-complexity-polytope-diameters-perfect}. Up to scaling, the circuit directions are exactly the vectors that alternate between $+1$ and $-1$ along a single cycle and are zero elsewhere. At the incidence vector of a perfect matching $M$, such a step is feasible exactly when the edges with coefficient $-1$ belong to $M$. The maximal step then exchanges these edges for the other edges of the cycle. Thus every step ends at another vertex, and the circuit diameter equals $D(G)$, so the result follows from Theorem~\ref{thm:main-diameter}.

\paragraph{AI Disclosure.}
The proofs of both main theorems were derived with support from OpenAI's GPT-6.1 Sol, after it was instructed to use some ideas that appeared in the reductions of Wulf \cite{wulf-2025-computing-polytope-diameter-even} and N\"obel and Steiner \cite{nobel-steiner-2026-complexity-polytope-diameters-perfect}. It was also used to develop the illustrative examples in the figures. The authors made all final decisions regarding the mathematical statements and proofs, and assume responsibility for all content.

\paragraph{Organization.}
In Section~\ref{sec:technical-overview}, we give an overview of the main ideas behind our two reductions. In Section~\ref{sec:preliminaries}, we introduce our notation and show how to reduce the maximum degree of a bipartite graph to three while preserving all flip distances. Section~\ref{sec:distance} contains the proof of Theorem~\ref{thm:main-distance} on the distance between two given perfect matchings. In Section~\ref{sec:diameter}, we turn to the diameter of the perfect matching polytope and prove Theorem~\ref{thm:main-diameter}.

\section{Technical Overview}
\label{sec:technical-overview}

\subsection{Distance}

For fixed $C>0$ and $0<\eps<1$, our goal is to map a $3$SAT formula to an $N$-vertex bipartite graph $G$ and two perfect matchings $M,M'$ such that $d_G(M,M')=2$ if the formula is satisfiable and $d_G(M,M')>2CN^{1-\eps}$ otherwise.
Our reduction goes through \emph{Directed Hamiltonian Cycle}, the problem of deciding whether a directed graph contains a directed cycle visiting every vertex exactly once.
Indeed, Ito, Kakimura, Kamiyama, Kobayashi, and Okamoto~\cite{ito-kakimura-kamiyama-kobayashi-okamoto-2022-shortest-reconfiguration-perfect-matchings} reduce this problem to deciding whether two given perfect matchings of a bipartite graph are at distance two.
Thus, by first reducing $3$SAT to \emph{Directed Hamiltonian Cycle} and then applying their reduction, we obtain the desired distance of two for satisfiable formulas.
For unsatisfiable formulas, however, the absence of a Hamiltonian cycle only guarantees a distance of at least three.
To amplify this gap, we need to modify the construction of the directed graph so that the distance remains two for satisfiable formulas and grows almost linearly with $N$ for unsatisfiable ones.

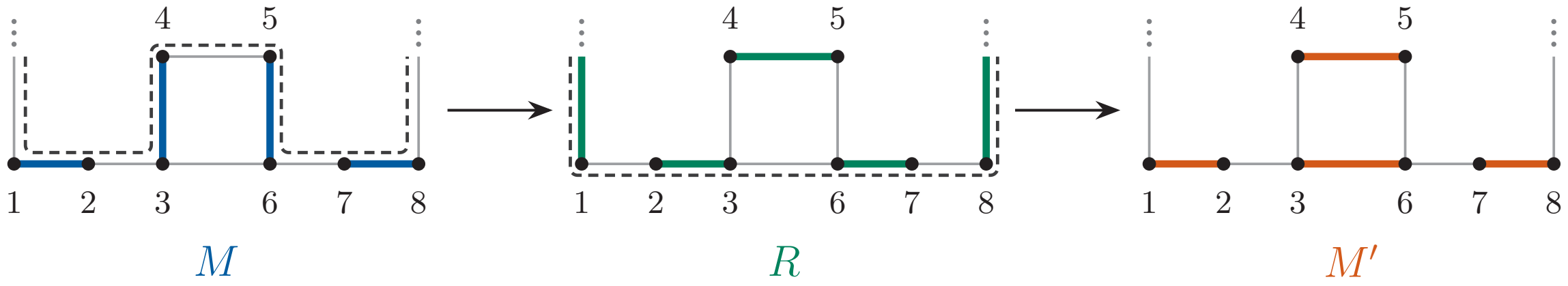
\begin{figure}[!htb]
\centering
\definecolor{firstMatching}{cmyk}{1,.59,0,.12}
\definecolor{middleMatching}{cmyk}{.97,0,.72,.29}
\definecolor{lastMatching}{cmyk}{0,.75,1,.14}
\begin{tikzpicture}[
    edge/.style={draw=black!45,line width=.7pt},
    matched/.style={draw=#1,line width=2pt},
    trace/.style={draw=black!90,line width=.9pt,rounded corners=2pt,
                  dash pattern=on 2.8pt off 1.8pt},
    flip/.style={-{Stealth[length=2.4mm]},line width=.75pt},
    number/.style={font=\footnotesize,inner sep=1pt}
]
\foreach \offset/\matching/\ink/\pairs in {
    0/M/firstMatching/{1/2,3/4,5/6,7/8},
    5.5/R/middleMatching/{in/1,2/3,4/5,6/7,8/out},
    11/M'/lastMatching/{1/2,3/6,4/5,7/8}}{
  \begin{scope}[shift={(\offset,0)}]
    \foreach \i/\pos in {1/-1.96,2/-1.24,3/-.52,6/.52,7/1.24,8/1.96}{
      \coordinate (v\i) at (\pos,0);
      \node[number,below] at (\pos,-.23) {$\i$};
    }
    \foreach \i/\pos in {4/-.52,5/.52}{
      \coordinate (v\i) at (\pos,1.04);
      \node[number,above] at (\pos,1.27) {$\i$};
    }
    \coordinate (vin) at (-1.96,1.04);
    \coordinate (vout) at (1.96,1.04);
    \draw[edge] (vin)--(v1)--(v2)--(v3)--(v4)--(v5)--(v6)--(v7)--(v8)--(vout)
                (v3)--(v6);
    \foreach \i/\j in \pairs
      \draw[matched=\ink] (v\i)--(v\j);
    \foreach \i in {1,...,8} \fill (v\i) circle (1.85pt);
    \foreach \pos in {-1.96,1.96}
      \foreach \level in {1.16,1.27,1.38} \fill[black!60] (\pos,\level) circle (.7pt);
    \node[font=\large,text=\ink] at (0,-.94) {$\matching$};
  \end{scope}
}
\draw[trace] (-1.85,1.04) -- (-1.85,.11) -- (-.63,.11) -- (-.63,1.15)
             -- (.63,1.15) -- (.63,.11) -- (1.85,.11) -- (1.85,1.04);
\draw[trace,shift={(5.5,0)}] (-2.07,1.04) -- (-2.07,-.11) -- (2.07,-.11) -- (2.07,1.04);
\draw[flip] (2.24,.52) -- (3.26,.52);
\draw[flip] (7.74,.52) -- (8.76,.52);
\end{tikzpicture}
\caption{The gadget of Ito, Kakimura, Kamiyama, Kobayashi, and Okamoto~\cite{ito-kakimura-kamiyama-kobayashi-okamoto-2022-shortest-reconfiguration-perfect-matchings}.
The entrance $1$ connects to the preceding gadget on the Hamiltonian cycle and the exit $8$ to the next.
Colored edges show the matching in each panel.
The dashed paths trace the two flips through the gadget.
The first, $M\triangle R$, visits all eight vertices.
The second, $R\triangle M'$, takes the shortcut from $3$ to $6$.}
\label{fig:ito-overview}
\end{figure}

To see what properties we need, recall from Figure~\ref{fig:squares} that by linking disjoint squares in a cyclic order, we can change the matching on all of them in two flips.
Ito, Kakimura, Kamiyama, Kobayashi, and Okamoto associate a square with each vertex of the directed graph and use its arcs to specify which squares may follow one another.
More precisely, they replace each vertex by a gadget consisting of a path on eight vertices and an extra edge joining the third and sixth vertices to form a square.
We call the first vertex of the path its \emph{entrance} and the last its \emph{exit}.
Each arc $uv$ gives an edge from the exit of the gadget for $u$ to the entrance of the gadget for $v$.
The matching $M$ pairs consecutive vertices along each path, starting at the entrance, and $M'$ is obtained by flipping every square, as illustrated by the first and last panels of Figure~\ref{fig:ito-overview}.

Given a Hamiltonian cycle, we match the exit of each gadget to the entrance of the next one along the cycle.
This leaves a unique way to match the remaining six vertices in each gadget, giving a perfect matching $R$.
Within each gadget, $M\triangle R$ goes through every vertex, while $R\triangle M'$ takes the shortcut from the third to the sixth vertex.
In both cases the edges between consecutive gadgets join these paths into a single cycle, giving the two flips from $M$ to $R$ and from $R$ to $M'$.
Also, one flip does not suffice since $M\triangle M'$ consists of several disjoint squares.

Which cycles can we flip at $M$?
Place the entrances on the left of the bipartition and orient matched edges from left to right and unmatched edges from right to left.
A cycle is then directed if and only if its edges alternate between matched and unmatched edges.
At $M$, the edges between gadgets follow the original arcs, and a directed cycle entering a gadget must traverse all eight vertices.
Indeed, the shortcut $6 \to 3$ points from the sixth vertex back to the third, which the cycle has already visited. 
Thus, the first flip either flips the central square of a single gadget or traverses multiple gadgets by following a directed cycle of the original graph.

Since we have to change the matching on every square, it is tempting to simply ensure that all directed cycles are short when the formula is unsatisfiable.
The difficulty is that the orientation depends on the \emph{current} matching. Each flip reverses the edges of its cycle, so much longer directed cycles may become available after just a few flips.
Cardinal and Steiner~\cite{cardinal-steiner-2025-inapproximability-shortest-paths-perfect} show how to extract a long directed cycle in the original graph from a short sequence of flips.
They then invoke the hardness of finding long cycles in directed graphs that admit a Hamiltonian cycle, due to Bj\"orklund, Husfeldt, and Khanna~\cite{bjorklund-husfeldt-khanna-2003-approximating-longest-directed-path}.

Our starting point is the observation that the matching still agrees with $M$ in every gadget untouched by the preceding flips.
We group the gadgets and bound how many groups a flip can visit \emph{for the first time}.
Since we must eventually visit every group, such a bound immediately gives a lower bound on the number of flips.

To this end, we use the construction of Bj\"orklund, Husfeldt, and Khanna~\cite{bjorklund-husfeldt-khanna-2003-approximating-longest-directed-path}, who map a $3$SAT formula to a directed graph $B$ on $b$ vertices, four of which are designated as terminals and labeled $1,2,3,4$.
If the formula is satisfiable, there are vertex-disjoint directed paths from $1$ to $2$ and from $3$ to $4$ that together cover $B$.
If it is unsatisfiable, no such pair exists even without the covering requirement.
We link $m$ copies $B_1,\ldots,B_m$ of $B$ in a chain, using the first pair of terminals to go forward and the second to come back.
Writing $j_i$ for terminal $j$ of $B_i$, we add the arcs $2_i\to 1_{i+1}$ and $4_{i+1}\to 3_i$ between consecutive copies, and $2_m\to 3_m$ and $4_1\to 1_1$ at the two ends.

We now apply the reduction of Ito, Kakimura, Kamiyama, Kobayashi, and Okamoto to the chain, with one group of gadgets per copy of $B$.
For a satisfiable formula, following the first path in each copy on the way out and the second on the way back gives a Hamiltonian cycle, and hence the desired two flips.
Suppose now that the formula is unsatisfiable.
We say that a flip \emph{visits} a copy if its cycle meets any gadget in the copy.
We claim that only the leftmost and rightmost copies visited by a flip can be visited for the first time.

\begin{figure}[!htb]
\centering
\definecolor{firstMatching}{cmyk}{1,.59,0,.12}
\begin{tikzpicture}[
    edge/.style={draw=black!45,line width=.7pt},
    matched/.style={draw=firstMatching,line width=2pt},
    trace/.style={draw=black!90,line width=.9pt,dash pattern=on 2.8pt off 1.8pt},
    direction/.style={draw=black!90,line width=.8pt,-{Stealth[length=2mm,width=1.7mm]}},
    terminal/.style={font=\small,inner sep=3pt}
]
\foreach \offset in {0,9.4}{
  \begin{scope}[shift={(\offset,0)}]
    \draw[draw=black!35,fill=firstMatching!4,rounded corners=3pt]
      (-2.6,-1.2) rectangle (2.6,1.2);
    \node[font=\small] at (0,0) {Copy $i$};
    \foreach \y in {-.65,.65}{
      \foreach \sign in {-1,1}{
        \begin{scope}[xscale=\sign]
          \draw[edge] (.54,\y)--(2.1,\y);
          \draw[matched] (.54,\y)--(1.06,\y) (1.58,\y)--(2.1,\y);
          \foreach \x in {.54,1.06,1.58,2.1} \fill (\x,\y) circle (1.85pt);
        \end{scope}
      }
      \foreach \x in {-.13,0,.13} \fill[black!60] (\x,\y) circle (.7pt);
    }
    \node[terminal,above] at (-2.1,.65) {$1_i$};
    \node[terminal,above] at ( 2.1,.65) {$2_i$};
    \node[terminal,below] at ( 2.1,-.65) {$3_i$};
    \node[terminal,below] at (-2.1,-.65) {$4_i$};
  \end{scope}
}
\foreach \sign in {-1,1}{
  \begin{scope}[xscale=\sign]
    \draw[edge] (2.1,.65)--(3.1,.65) arc[start angle=90,end angle=-90,radius=.65]
      -- (2.1,-.65);
    \foreach \y in {-.65,.65}
      \foreach \x in {2.1,3.1} \fill (\x,\y) circle (1.85pt);
  \end{scope}
}
\draw[trace] (-3.1,.51)--(3.1,.51) arc[start angle=90,end angle=-90,radius=.51]
    --(-3.1,-.51) arc[start angle=-90,end angle=-270,radius=.51]--cycle;
\foreach \x in {-2.6,2.6}{
  \draw[direction] (\x-.1,.51)--(\x+.1,.51);
  \draw[direction] (\x+.1,-.51)--(\x-.1,-.51);
}
\draw[-{Stealth[length=2.4mm]},line width=.75pt] (4.25,0)--(6.3,0);
\node[font=\small,above] at (5.275,0) {Keep only};
\node[font=\small,below] at (5.275,0) {copy $i$};
\foreach \y in {-.51,.51}
  \draw[trace] (7.3,\y)--(11.5,\y);
\draw[direction] (9.3,.51)--(9.5,.51);
\draw[direction] (9.5,-.51)--(9.3,-.51);
\end{tikzpicture}
\caption{Suppose a flip visits $B_i$ for the first time and also visits copies on both sides of $B_i$. Its cycle (dashed) must then enter at $1_i$ and $3_i$ and leave at $2_i$ and $4_i$, respectively. The blue edges belong to $M$, and the gray arcs represent the portions of the cycle outside $B_i$. The right panel shows the two paths that remain inside $B_i$ after we cut the four connecting edges.}
\label{fig:middle-overview}
\end{figure}
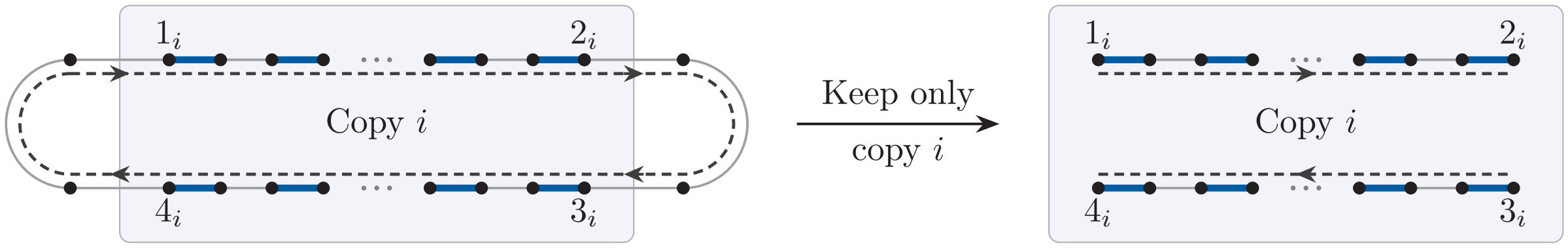

Indeed, consider a copy $B_i$ strictly between these two.
Since the cycle visits copies on both sides of $B_i$, it must cross each of its two boundaries and then cross back.
There are only two edges across each boundary.
Thus the cycle uses all four connecting edges of the copy (Figure~\ref{fig:middle-overview}).
If we follow the cycle starting outside the copy, we enter it twice and leave it twice.
The portion of the cycle from each entry to the next exit is a path inside the copy.
These two paths are vertex-disjoint since the cycle is simple.
Both paths must join opposite sides, since returning to the same side on each path would give two separate cycles.

If this were the first visit to the copy, the orientation throughout it would still be the one induced by $M$. By the directions of the four connecting arcs, the path entering at terminal $1$ must therefore leave at terminal $2$, and the one entering at terminal $3$ must leave at terminal $4$. Also, each path uses all eight vertices of every gadget it enters, so the two paths cannot share a gadget. Thus, contracting each gadget back to its corresponding vertex in $B$ gives two vertex-disjoint directed paths from $1$ to $2$ and from $3$ to $4$. However, recall that we are working under the assumption that the formula is unsatisfiable and, in this case, $B$ does not admit two vertex-disjoint directed paths from $1$ to $2$ and from $3$ to $4$. Thus, we get a contradiction, and so some previous flip must have already visited this copy.

Since $M'$ differs from $M$ in every copy and each flip visits at most two new copies, we need at least $\lceil m/2\rceil$ flips. The graph $B$ has $b$ vertices and $\bigO{b}$ arcs, so $N=\bigTh{mb}$. Taking $m = b^a$ for a fixed integer $a > 1/\eps-1$ gives $m/N^{1-\eps}=\bigTh{b^{\eps(a+1)-1}}$, which can be arbitrarily large, for large enough $b$. Thus, $\lceil m/2\rceil > 2CN^{1-\eps}$ for sufficiently large $b$ which implies the result of Theorem~\ref{thm:distance-hardness}.

\subsection{Diameter}

For fixed $C\geq 1$, given a $3$SAT formula, we want to construct a bipartite graph $G$ and a threshold $t$ such that $D(G)\leq t$ if the formula is satisfiable and $D(G)>Ct$ otherwise. Our idea is the following: suppose we have a bipartite graph with $q$ \emph{marked edges} and want to go from a perfect matching containing all marked edges to one avoiding them. If each flip uses at most $r$ marked edges, we need at least $q/r$ flips, since each marked edge must be removed at least once. In fact, for an unsatisfiable formula, we will show that every simple cycle contains at most $r$ marked edges. For a satisfiable formula, we want a single alternating cycle whose flip removes all $q$ marked edges. Later, we will substitute each marked edge with an entire graph, and we will use this cycle to change the matchings simultaneously in all such graphs.

How can we control the number of marked edges on a cycle?
Wulf~\cite{wulf-2025-computing-polytope-diameter-even} gives a reduction from $3$SAT to an undirected graph $H$ on $s\geq 3$ vertices.
If the formula is satisfiable, $H$ has a Hamiltonian cycle.
If it is unsatisfiable, every closed walk in $H$ visits fewer than $(1-\eps_0)s$ vertices exactly once, for some fixed $0<\eps_0<1/3$.

We would like each marked edge on a simple cycle to correspond to a vertex visited exactly once by a closed walk in $H$. To this end, following N\"obel and Steiner~\cite{nobel-steiner-2026-complexity-polytope-diameters-perfect}, we split each vertex $v$ into a left vertex $v^+$ and a right vertex $v^-$ joined by a marked edge.
Each edge $uv$ of $H$ gives two unmarked edges $u^+v^-$ and $v^+u^-$.
The $q=s$ marked edges form a perfect matching.
Given a Hamiltonian cycle, matching each $v^+$ to the right copy of its successor gives a second perfect matching.
The two matchings together form a single alternating cycle, so one flip removes all the marked edges.
Conversely, consider any simple cycle in the resulting graph. Identifying $v^+$ and $v^-$ with $v$ for every vertex $v$ and omitting the steps corresponding to marked edges gives a closed walk in $H$. Each marked edge $v^+ v^-$ on the cycle corresponds to a single visit to $v$, since the cycle cannot use either copy again. Thus, for an unsatisfiable formula, every simple cycle contains at most $r = \lfloor(1 - \eps_0) q \rfloor$ marked edges, noting that $r \geq 2$, since $q \geq 3$ and $\eps_0 < 1/3$.

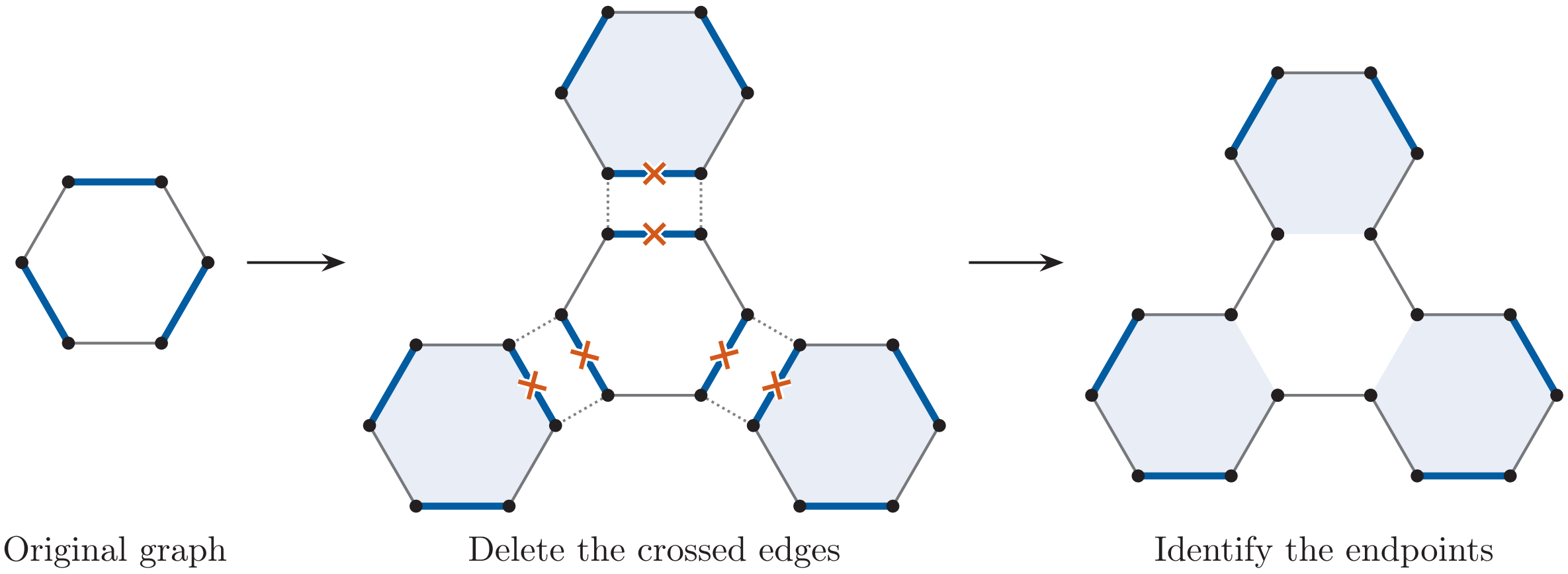
\begin{figure}[!htb]
\centering
\definecolor{markBlue}{cmyk}{1,.59,0,.12}
\definecolor{deleteOrange}{cmyk}{0,.75,1,.14}
\begin{tikzpicture}[
    x=.93cm,y=.93cm,
    edge/.style={draw=black!65,line width=.8pt},
    marked edge/.style={draw=markBlue,line width=2pt},
    cross out/.style={draw=deleteOrange,line width=1.25pt,
                      preaction={draw=white,line width=2.6pt}},
    guide/.style={draw=black!60,densely dotted,line width=.75pt},
    arrow/.style={-{Stealth[length=2.4mm]},line width=.75pt},
    label text/.style={font=\small,inner sep=1pt}
]
\pgfmathsetmacro{\rise}{sqrt(3)/2}
\def\markedEdge{\draw[marked edge] (-.5,\rise)--(.5,\rise);}
\def\deletedEdge{%
  \markedEdge
  \draw[cross out] (-.11,\rise-.11)--(.11,\rise+.11)
                   (-.11,\rise+.11)--(.11,\rise-.11);
}
\def\drawHexagon#1#2{%
  \foreach \turn in {0,120,240}{
    \begin{scope}[rotate=\turn]
      \draw[edge] (.5,\rise)--(1,0);
      \ifnum\turn=0 #1\else #2\fi
    \end{scope}
  }
  \foreach \turn in {0,120,240}
    \foreach \x in {-.5,.5} \fill ([rotate=\turn]\x,\rise) circle (1.85pt);
}
\begin{scope}[shift={(0,.56)}]
  \drawHexagon{\markedEdge}{\markedEdge}
\end{scope}
\foreach \offset/\gap in {5.8/.65,13/0}{
  \begin{scope}[shift={(\offset,0)}]
    \foreach \turn in {0,120,240}{
      \begin{scope}[rotate=\turn]
        \ifdim\gap pt>0pt
          \foreach \x in {-.5,.5} \draw[guide] (\x,\rise)--(\x,\rise+\gap);
        \fi
        \begin{scope}[shift={(0,2*\rise+\gap)},yscale=-1]
          \fill[markBlue!7] (1,0)--(.5,\rise)--(-.5,\rise)--(-1,0)
             --(-.5,-\rise)--(.5,-\rise)--cycle;
          \ifdim\gap pt>0pt
            \drawHexagon{\deletedEdge}{\markedEdge}
          \else
            \drawHexagon{}{\markedEdge}
          \fi
        \end{scope}
      \end{scope}
    }
    \ifdim\gap pt>0pt
      \drawHexagon{\deletedEdge}{\deletedEdge}
    \else
      \drawHexagon{}{}
    \fi
  \end{scope}
}
\draw[arrow] (1.42,.56)--(2.48,.56);
\draw[arrow] (9.18,.56)--(10.2,.56);
\node[label text] at (0,-2.55) {Original graph};
\node[label text] at (5.8,-2.55) {Delete the crossed edges};
\node[label text] at (13,-2.55) {Identify the endpoints};
\end{tikzpicture}
\caption{One round of substitution on a six-cycle with $q=3$ marked edges, shown in blue.
Each shaded hexagon is a copy of the original graph.
The crosses indicate the edges we delete, one in the original graph and one in the copy for each replacement.
Each dotted line joins two vertices that we identify.
Each copy contributes two marked edges, giving six in total.}
\label{fig:substitution-overview}
\end{figure}

So far we have $r/q \leq 1 - \eps_0$. To make this fraction arbitrarily small, we replace each marked edge by a fresh copy of the marked graph. We show how this process squares this upper bound while preserving the existence of a single flip removing all marked edges in the satisfiable case. To do this, we delete the edge being replaced and a designated marked edge of the copy, and identify their corresponding endpoints (Figure~\ref{fig:substitution-overview}). In the satisfiable case, deleting the designated edge opens the alternating cycle in the copy into a path that can take the place of the original edge.
The substitution gives $q(q-1)$ new marked edges and allows us to apply the bound $r$ \emph{twice}, first to the number of copies a simple cycle traverses and then to the number of marked edges it uses within each copy.

Suppose the formula is unsatisfiable and consider any simple cycle in the graph obtained after the substitution. If the cycle lies entirely inside a single copy, it contains at most $r \leq r(r-1)$ marked edges, since $r\geq 2$. Otherwise, recall that each copy shares exactly two vertices with the original graph. Thus, unless the cycle lies entirely inside a single copy, it must enter each copy it traverses at one endpoint and leave at the other. Replacing each such path by the corresponding marked edge gives a simple cycle in the original graph. Since this cycle contains at most $r$ marked edges, our cycle can traverse at most $r$ copies.

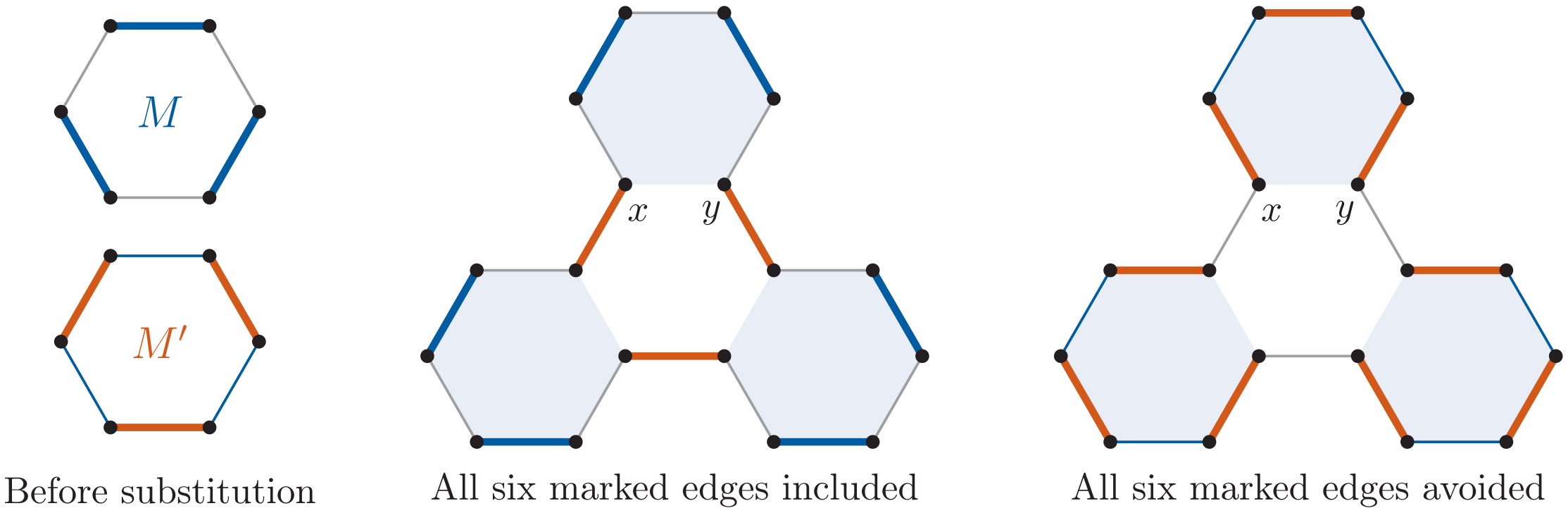
\begin{figure}[!htb]
\centering
\definecolor{firstMatching}{cmyk}{1,.59,0,.12}
\definecolor{lastMatching}{cmyk}{0,.75,1,.14}
\begin{tikzpicture}[
    x=.93cm,y=.93cm,
    unused/.style={draw=black!45,line width=.7pt},
    unused marked edge/.style={draw=firstMatching,line width=.7pt},
    matched/.style={draw=#1,line width=2pt},
    label text/.style={font=\small,inner sep=1pt}
]
\pgfmathsetmacro{\rise}{sqrt(3)/2}
\def\inputMatching#1#2{%
  \foreach \turn in {0,120,240}{
    \begin{scope}[rotate=\turn]
      \draw[#1] (-.5,\rise)--(.5,\rise);
      \draw[#2] (.5,\rise)--(1,0);
    \end{scope}
  }
  \foreach \turn in {0,120,240}
    \foreach \x in {-.5,.5} \fill ([rotate=\turn]\x,\rise) circle (1.85pt);
}
\begin{scope}[shift={(0,1.6)}]
  \inputMatching{matched=firstMatching}{unused}
  \node[font=\large,text=firstMatching] at (0,0) {$M$};
\end{scope}
\begin{scope}[shift={(0,-.72)}]
  \inputMatching{unused marked edge}{matched=lastMatching}
  \node[font=\large,text=lastMatching] at (0,0) {$M'$};
\end{scope}
\def\afterSubstitution{%
  \foreach \turn in {0,120,240}{
    \begin{scope}[rotate=\turn]
      \fill[firstMatching!7] (-.5,\rise)--(-1,2*\rise)--(-.5,3*\rise)
        --(.5,3*\rise)--(1,2*\rise)--(.5,\rise)--cycle;
      \draw[original edge] (.5,\rise)--(1,0);
      \draw[copy edge] (-.5,\rise)--(-1,2*\rise)
        (-.5,3*\rise)--(.5,3*\rise) (1,2*\rise)--(.5,\rise);
      \draw[copy marked edge] (-1,2*\rise)--(-.5,3*\rise) (.5,3*\rise)--(1,2*\rise);
    \end{scope}
  }
  \foreach \turn in {0,120,240}{
    \begin{scope}[rotate=\turn]
      \foreach \s in {-1,1}
        \fill (.5*\s,\rise) circle (1.85pt) (\s,2*\rise) circle (1.85pt)
          (.5*\s,3*\rise) circle (1.85pt);
    \end{scope}
  }
  \node[label text] at (-.37,.58) {$x$};
  \node[label text] at (.37,.58) {$y$};
}
\begin{scope}[shift={(5.2,0)},original edge/.style={matched=lastMatching},
    copy edge/.style={unused},copy marked edge/.style={matched=firstMatching}]
  \afterSubstitution
\end{scope}
\begin{scope}[shift={(11.6,0)},original edge/.style={unused},
    copy edge/.style={matched=lastMatching},copy marked edge/.style={unused marked edge}]
  \afterSubstitution
\end{scope}
\node[label text] at (0,-2.22) {Before substitution};
\node[label text] at (5.2,-2.22) {All six marked edges included};
\node[label text] at (11.6,-2.22) {All six marked edges avoided};
\end{tikzpicture}
\caption{The two perfect matchings for the example in Figure~\ref{fig:substitution-overview}.
Blue edges are marked, and thick edges form the indicated matching.
In the middle, $M'$ matches the shared vertices $x$ and $y$ in the original graph.
On the right, $M'$ matches them inside the top copy.
Here $M$ consists entirely of marked edges, so the matching on the right uses no edge of the original graph.}
\label{fig:substitution-matchings}
\end{figure}

Furthermore, observe that restoring the deleted marked edge closes the path inside the copy into a simple cycle of the original graph containing at most $r$ marked edges, one of which is the edge we just restored. Thus, the path itself contains at most $r-1$ marked edges, giving us a total of at most $r(r-1)$ marked edges. Therefore, the fraction of marked edges a simple cycle can use is at most
\[
    \frac{r(r-1)}{q(q-1)}\leq \left(\frac{r}{q}\right)^2.
\]
We also need to preserve two perfect matchings, one containing all marked edges and one avoiding them.
Initially the marked edges themselves form the first matching, and we find the second by deleting the marked edges and testing for a perfect matching.
If none exists, the formula is unsatisfiable, since a Hamiltonian cycle would have supplied such a matching.
If such a matching exists, let $M$ and $M'$ denote the perfect matchings containing all marked edges and avoiding all marked edges, respectively.
To obtain a perfect matching containing all new marked edges, we first use $M'$ in the original graph (Figure~\ref{fig:substitution-matchings}, middle).
Since none of its edges were deleted, $M'$ still covers every vertex of the original graph, including the two vertices shared with each copy.
For the marked edges inside each copy, we use $M$ minus the deleted marked edge.
This covers all the remaining marked edges and leaves precisely the two shared vertices unmatched within the copy, both of which are already matched in the original graph by $M'$.

To obtain a perfect matching avoiding all new marked edges, we reverse the roles of $M$ and $M'$ (Figure~\ref{fig:substitution-matchings}, right).
In the original graph, we use $M$ minus all its marked edges, leaving precisely the endpoints of the replaced edges unmatched.
Inside each copy, we use $M'$, which, since it avoided the deleted edge, still covers every vertex of the copy, including the two shared vertices.

For a satisfiable formula, we can apply this construction to the two perfect matchings differing on a single cycle through all marked edges.
Inside each copy, deleting the designated marked edge opens this cycle into a path, and substituting these paths for the marked edges on the original cycle gives a single alternating cycle through all new marked edges. Thus, in the satisfiable case, we preserve the existence of a single flip removing all marked edges, while in the unsatisfiable case, we square the upper bound on $r/q$, the fraction of marked edges that any simple cycle can use. After $j$ rounds, this fraction is at most $(1-\eps_0)^{2^j}$, so a constant number of rounds suffices to make $q/r > 4C$ while keeping the graph polynomial in size (Lemma~\ref{lem:marked-amplification}).

We call the marked graph obtained after the last round of substitutions the \emph{base graph} and let $h$ denote the number of vertices on each side of its bipartition.
So far, we have shown that, if the formula is unsatisfiable, the two perfect matchings containing and avoiding all marked edges are at distance at least $q/r > 4C$, which gives us a lower bound on the diameter. For the satisfiable case, we need to show an upper bound on the distance between every pair of perfect matchings.

Since $q/r > 4C$, it would suffice to show that, if the formula is satisfiable, any two perfect matchings $M$ and $M'$ of the base graph are at distance at most $4$. Fix a pair $M, M'$ of perfect matchings. Flipping the cycles in $ M \triangle M'$ one at a time gives an upper bound of $h/2$ flips, since all cycles are vertex-disjoint, each has length at least four, and there are $2h$ vertices in total. Furthermore, performing additional rounds of substitution does not resolve this issue. Indeed, since the marked edges form a matching, we have $q\leq h$ and, since $r\geq 2$, our lower bound of $q/r$ can never exceed our upper bound of $h/2$.

\begin{figure}[!htb]
\centering
\definecolor{firstMatching}{cmyk}{1,.59,0,.12}
\definecolor{lastMatching}{cmyk}{0,.75,1,.14}
\begin{tikzpicture}[
    edge/.style={draw=black!45,line width=.7pt},
    matched/.style={draw=firstMatching,line width=2pt},
    trace/.style={draw=black!90,line width=.9pt,rounded corners=2pt,
                  dash pattern=on 2.8pt off 1.8pt},
    flip/.style={-{Stealth[length=2.4mm]},line width=.75pt},
    label text/.style={font=\small}
]
\def\drawTower#1#2{%
  \draw[edge] (0,0)--(0,2.4) (1.1,0)--(1.1,2.4);
  \foreach \i in {0,...,3} \draw[edge] (0,.8*\i)--(1.1,.8*\i);
  \foreach \i in {#1} \draw[matched] (0,.8*\i)--(1.1,.8*\i);
  \ifnum#2>0
    \foreach \x in {0,1.1} \draw[matched] (\x,.8*#2)--++(0,.8);
  \fi
  \foreach \i in {0,...,3}
    \foreach \x in {0,1.1} \fill (\x,.8*\i) circle (1.85pt);
}
\draw[edge] (-.4,0)--(0,0) (7.3,0)--(7.7,0);
\draw[matched] (0,0)--(1,0) (2.1,0)--(3.1,0) (4.2,0)--(5.2,0) (6.3,0)--(7.3,0);
\foreach \x in {0,7.3} \fill (\x,0) circle (1.85pt);
\begin{scope}[xshift=1cm]   \drawTower{1,2,3}{0} \end{scope}
\begin{scope}[xshift=3.1cm] \drawTower{3}{1}     \end{scope}
\begin{scope}[xshift=5.2cm] \drawTower{1}{2}     \end{scope}
\draw[trace] (-.4,-.12)--(1.12,-.12)--(1.12,.68)--(1.98,.68)--(1.98,-.12)
    --(3.22,-.12)--(3.22,2.28)--(4.08,2.28)--(4.08,-.12)
    --(5.32,-.12)--(5.32,.68)--(6.18,.68)--(6.18,-.12)--(7.7,-.12);
\draw[black!55,thin] (2.6,-.23)--(2.6,-.43) (4.7,-.23)--(4.7,-.43);
\node[label text] at (3.65,-.7) {Shared port edges};
\foreach \offset/\ink/\before in {9.3/firstMatching/1,13.3/lastMatching/0}{
  \begin{scope}[shift={(\offset,0)},matched/.style={draw=\ink,line width=2pt}]
    \draw[matched] (-.65,0)--(0,0) (1.1,0)--(1.75,0);
    \foreach \x in {-.65,1.75} \fill (\x,0) circle (1.85pt);
    \ifnum\before=1
      \drawTower{1}{2}
      \draw[trace] (.12,1.72) rectangle (.98,2.28);
    \else
      \drawTower{1,2,3}{0}
    \fi
  \end{scope}
}
\draw[flip] (11.32,1.2)--(12.38,1.2);
\node[label text] at (11.85,-.7) {A flip confined to the last tower};
\end{tikzpicture}
\caption{An example of a city with $w=3$ towers of height $h=3$.
The dashed path uses each shared port edge once.
A matched rung prevents it from reaching the top of the last tower.
Flipping the top square alone (right) does not count as a visit to the city.}
\label{fig:city-overview}
\end{figure}
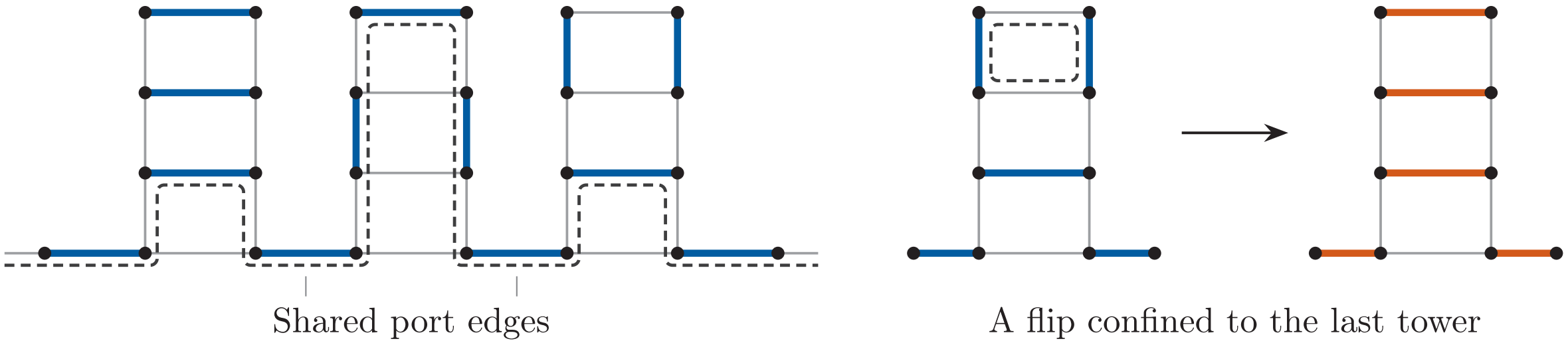

To overcome this issue, we use a different process. Specifically, we replace each of the $q$ marked edges $u v$ of the base graph by a chain of \emph{towers} with endpoints $u$ and $v$, as in the construction of N\"obel and Steiner~\cite{nobel-steiner-2026-complexity-polytope-diameters-perfect}. Following Wulf~\cite[Section~4.3]{wulf-2025-computing-polytope-diameter-even}, we call such a chain a \emph{city} (Figure~\ref{fig:city-overview}). We denote the resulting graph by $G$ and say that a flip \emph{visits} a city if its cycle traverses it from end to end. To bound the diameter of $G$, we adapt Wulf's arguments for visiting all cities simultaneously and counting visits to individual cities. Suppose the formula is satisfiable and let $M, M'$ be any two perfect matchings of $G$. We use at most $h$ flips on each to make them agree with a fixed perfect matching at every vertex of the base graph. The resulting matchings $\widehat{M}$ and $\widehat{M}'$ can then differ only inside the cities. We get from $\widehat{M}$ to $\widehat{M}'$ in $2h$ flips, each visiting all $q$ cities. Thus,
\[
    M \xrightarrow{\leq h\text{ flips}} \widehat{M}
      \xrightarrow{2h\text{ flips}} \widehat{M}'
      \xrightarrow{\leq h\text{ flips}} M',
    \qquad\text{and hence}\qquad D(G)\leq h+2h+h=4h.
\]
Of course, our original lower bound of $q/r$ for the unsatisfiable case is now insufficient and, to get our contradiction, we need to boost it to a factor greater than $4Ch$. Recall that we obtained the lower bound of $q/r$ by observing that each marked edge had to be removed at least once. To get the required boost, we construct two perfect matchings such that any sequence of at most $4Ch$ flips between them must visit each city at least $h$ times. Since a flip can visit at most $r$ cities, this would require at least $hq/r > 4Ch$ flips, a contradiction. We use towers of height $h$ to force these repeated visits. A flip confined to a single tower, however, can change its matching without visiting the city. We therefore use $ w > 4Ch$ towers per city, so that in any sequence of at most $4Ch$ flips, each city has at least one tower in which no such flip occurs.

First, we explain how a flip can change the matching inside a tower. A tower of height $h$ is a ladder with $h+1$ rungs and an extra edge, called a \emph{port edge}, at each endpoint of the bottom rung.
We join consecutive towers by identifying the right port edge of one with the left port edge of the next.
We call an alternating path through a tower from one port edge to the other a \emph{passage}.
A flip that uses an edge of the ladder is either confined to that ladder or uses both adjacent port edges.
In the latter case, it must also use both port edges of each neighboring tower, and hence makes one passage through \emph{every} tower in the city (Figure~\ref{fig:city-overview}).

To see why a flip can visit at most $r$ cities if the formula is unsatisfiable, recall that every simple cycle of the base graph contains at most $r$ marked edges.
Consider a flip visiting at least one city and replace each traversal of a city by the corresponding marked edge. This gives a simple cycle in the base graph containing exactly one marked edge for each city visited by the flip. Thus, a flip can visit at most $r$ cities.

It remains to construct two perfect matchings $M, M'$ of $G$ such that any sequence of at most $4Ch$ flips from $M$ to $M'$ must visit each city at least $h$ times.

Recall the perfect matching of the base graph containing all marked edges. We extend it to a perfect matching $M'$ of $G$ by retaining its unmarked edges and matching all port edges and all $h$ rungs above the bottom rung of each tower.
We obtain $M$ from $M'$ by replacing the two highest rungs in every tower by the vertical sides of its top square.
Thus, to get from $M$ to $M'$, we need to restore these two rungs in every tower.

Consider a single tower and suppose first that we can only change its matching by making passages through it. A passage starts at the bottom of one side of the ladder and ends at the bottom of the other, so it must cross a rung. Once it does, it has visited both vertices at that level.
Going higher would force it to revisit one of them on the way down, while crossing a lower rung would take it back to a vertex it visited on the way up.
Thus, each passage changes the status of exactly one rung.
Note that it cannot ascend past a matched rung $u v$, since the two vertical edges incident to $u$ are both unmatched and thus cannot be consecutive on an alternating path.
Therefore, before we can reach the top rung, we have to remove the $h-2$ matched rungs below the top square, one per passage.

Just before the first passage that reaches the top, all $h$ rungs above the bottom rung are absent.
We must now insert all $h$ of them, again one per passage, starting with the top rung.
This gives a total of at least $(h-2)+h=2h-2$ passages.
Of course, we can restore both missing rungs of a tower simply by flipping its top square, as on the right of Figure~\ref{fig:city-overview},
which is why we use a chain of towers for each marked edge.
We choose $w=(2h-2)q$, so that $w\geq hq>4Ch$.
Consider any sequence of fewer than $w$ flips from $M$ to $M'$ and fix a city.
If we performed a separate flip inside each tower, we would already need $w$ flips in this city alone.
Thus, there is a tower whose matching changes only when we visit the city, forcing at least $2h-2\geq h$ visits.

Since this holds for \emph{each} city and a flip visits at most $r$ cities, the $q(2h-2)$ required visits take at least $(2h-2)q/r$ flips.
This lower bound also holds for sequences of length at least $w$, since $w=(2h-2)q$.
We thus obtain that
\[
    D(G)\geq d_G(M,M')\geq (2h-2)\frac{q}{r}\geq h\frac{q}{r}>4Ch.
\]

Suppose now that the formula is satisfiable and let $M$ and $M'$ be any two perfect matchings of $G$.
Recall that, in this case, the base graph admits a perfect matching containing all marked edges and a single alternating cycle $\Gamma$ whose flip removes all of them.
Our goal is to use $\Gamma$ to visit all $q$ cities simultaneously.
To this end, we extend this perfect matching to a \emph{reference matching} of $G$ as above, with all port edges and all rungs above the bottom rung matched.

To obtain $\widehat{M}$, we consider the symmetric difference of $M$ and the reference matching, and flip each cycle containing a left vertex of the base graph. Since the cycles are vertex-disjoint, there are at most $h$ such flips.
Now $\widehat{M}$ agrees with the reference matching on all unmarked edges of the base graph and on the port edge incident to the left endpoint of each replaced edge. Observe that, in any perfect matching of $G$, either both port edges of a tower are matched or neither is, since matching just one of them would leave an odd number of vertices to be matched within the ladder. Since consecutive towers share a port edge, it follows that all port edges of every city are matched in $\widehat{M}$. We obtain $\widehat{M}'$ from $M'$ in the same way, so $\widehat{M}$ and $\widehat{M}'$ can differ only inside the ladders.
Finally, a result of Wulf \cite[Lemma~10]{wulf-2025-computing-polytope-diameter-even} shows that any two perfect matchings of a tower in which both port edges are matched can be connected by exactly $2h$ passages, and thus we can get from $\widehat{M}$ to $\widehat{M}'$ in $2h$ flips, assuming that we can perform the first passage in every tower simultaneously, then the second passage, and so on.

Indeed, within each city the first passages join into a single alternating path, using each shared port edge once.
We substitute these paths for the marked edges of $\Gamma$.
Each path begins and ends with a matched edge, and the edges of $\Gamma$ adjacent to the replaced edge are unmatched.
Thus, we obtain a single alternating cycle in $G$, whose flip performs the first passage in \emph{every} tower.
Now all port edges are unmatched and the edges of $\Gamma$ adjacent to the replaced edges are matched, so the second passages again give a single alternating cycle, and repeating this argument gives the desired $2h$ flips. After this, the matching inside each tower agrees with $\widehat{M}'$ and, since $2h$ is even, all unmarked edges of $\Gamma$ have returned to their original status. Thus, $D(G) \leq 4h$ for a satisfiable formula and $D(G) > 4Ch$ otherwise, giving the desired gap for $t = 4h$.

\section{Preliminaries}
\label{sec:preliminaries}

For a bipartite graph $G=(L,R;E)$ on $N$ vertices, let $\cM(G)$ be the set of perfect matchings of $G$, i.e., subsets of $E$ meeting each vertex exactly once.
Whenever we consider the perfect matching polytope
\[
    \cP(G)=\operatorname{conv}\{\chi^M:M\in\cM(G)\},
\]
we assume $\cM(G)\ne\varnothing$. Here $\chi^M\in\{0,1\}^E$ is the incidence vector of $M$. All graphs considered in this paper are simple.

A cycle $\Gamma$ is \emph{$M$-alternating} if its edges alternate between $M$ and $E\setminus M$.
Equivalently, $\Gamma$ is directed when we orient the edges of $M$ from left to right and all other edges from right to left.
Flipping an $M$-alternating cycle $\Gamma$ replaces $M$ by the perfect matching $M\triangle\Gamma$.
By Chv\'atal's adjacency criterion~\cite{chvatal-1975-certain-polytopes-associated-graphs}, each flip corresponds to an edge of $\cP(G)$ and conversely.
Thus $d_G(M,M')$ is the minimum length $\ell$ of a sequence $M=M_0,\ldots,M_\ell=M'$ of perfect matchings in which each consecutive pair differs by one flip, and
\[
    D(G)=\max_{M,M'\in\cM(G)}d_G(M,M').
\]

\begin{lemma}\label{lem:degree-reduction}
Given a bipartite graph $G$ with a perfect matching, we can construct in polynomial time a bipartite graph $\widetilde G$ of maximum degree at most three on $4|E(G)|-|V(G)|$ vertices and a polynomial-time computable bijection $M\mapsto\widetilde M$ between their perfect matchings such that
\[
    d_{\widetilde G}(\widetilde M,\widetilde M')=d_G(M,M')
    \qquad\text{for all }M,M'\in\cM(G).
\]
In particular, $D(\widetilde G)=D(G)$.
\end{lemma}

\begin{proof}
We apply to every vertex the path replacement described in~\cite[Step~T2]{bampis-giannakos-karzanov-manoussakis-milis-2000-perfect-matching-general-vs}.
For a vertex $v$ of degree $k$, order its incident edges $e_1,\ldots,e_k$, replace $v$ by the path
\[
    a_1,z_1,a_2,z_2,\ldots,a_{k-1},z_{k-1},a_k,
\]
and attach $e_i$ to $a_i$ (Figure~\ref{fig:degree-reduction}).
For $k=1$ the path consists of $a_1$ alone.
Placing the $a_i$ on the same side as $v$ and the $z_i$ on the opposite side preserves bipartiteness.
The maximum degree is at most three, and the number of vertices is $\sum_v(2\deg_G(v)-1)=4|E(G)|-|V(G)|$.

\begin{figure}[htb]
\centering
\definecolor{firstMatching}{cmyk}{1,.59,0,.12}
\definecolor{lastMatching}{cmyk}{0,.75,1,.14}
\begin{tikzpicture}[
    edge/.style={draw=black!45,line width=.7pt},
    matched/.style={draw=#1,line width=2pt},
    every node/.style={font=\small,inner sep=2pt}
]
\foreach \i/\x in {1/-1.2,2/-.4,3/.4,4/1.2}
    \draw[edge] (0,0)--(\x,-.85) node[below] {$e_{\i}$};
\fill (0,0) circle (1.85pt) node[above] {$v$};
\draw[-{Stealth[length=2.4mm]},line width=.75pt] (1.52,-.42)--(2.35,-.42);
\foreach \offset/\index/\ink/\name in {2.8/2/firstMatching/{\widetilde M},8.7/3/lastMatching/{\widetilde M'}}{
  \begin{scope}[shift={(\offset,0)},x=.78cm]
    \draw[edge] (0,0)--(6,0);
    \foreach \i in {1,...,4}
      \draw[edge] (2*\i-2,0)--++(0,-.85) node[below] {$e_{\i}$};
    \draw[matched=\ink] (2*\index-2,0)--++(0,-.85);
    \foreach \i in {1,2,3}{
      \ifnum\i<\index
        \draw[matched=\ink] (2*\i-1,0)--++(-1,0);
      \else
        \draw[matched=\ink] (2*\i-1,0)--++(1,0);
      \fi
      \fill (2*\i-1,0) circle (1.85pt) node[above] {$z_{\i}$};
    }
    \foreach \i in {1,...,4}
      \fill (2*\i-2,0) circle (1.85pt) node[above] {$a_{\i}$};
    \node[text=\ink] at (3,-1.65) {$\name$};
  \end{scope}
}
\end{tikzpicture}
\caption{Replacing a vertex of degree four. Choosing $e_3$ instead of $e_2$ replaces $z_2a_3$ by $z_2a_2$ inside the path.}
\label{fig:degree-reduction}
\end{figure}
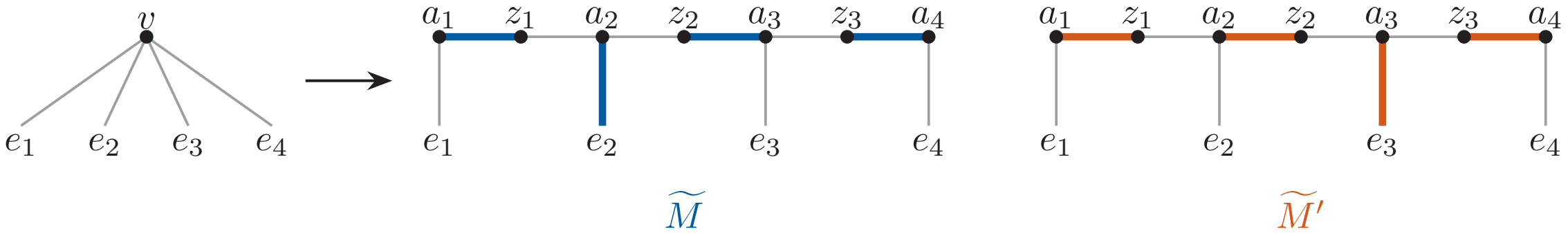

In any perfect matching of $\widetilde G$, the $k-1$ vertices $z_1,\ldots,z_{k-1}$ are matched to distinct vertices among $a_1,\ldots,a_k$, leaving exactly one vertex to be matched along an original edge.
The selected original edges thus form a perfect matching of $G$.
Conversely, choosing $e_i$ leaves $2(i-1)$ vertices before $a_i$ and $2(k-i)$ vertices after it, with a unique perfect matching on each side.
This gives the bijection.

If $M$ uses $e_i$, then $\widetilde M$ pairs $z_j$ with $a_j$ for $j<i$ and with $a_{j+1}$ for $j\geq i$.
Hence, if $M'$ uses $e_{i'}$, the symmetric difference inside the path is precisely the subpath from $a_i$ to $a_{i'}$.
Thus each cycle of $M\triangle M'$ expands to one cycle of $\widetilde M\triangle\widetilde M'$, and these cycles remain vertex-disjoint.
The bijection preserves adjacency in both directions and hence all distances.
\end{proof}

\section{Inapproximability of the Distance}
\label{sec:distance}

In this section, we prove the following theorem, from which Theorem~\ref{thm:main-distance} follows.

\begin{theorem}\label{thm:distance-hardness}
Fix $C>0$, $0<\eps<1$ and a positive integer $N_0$ with $CN_0^{1-\eps}\geq1$.
Given an $N$-vertex bipartite graph $G$ of maximum degree at most three with $N\geq N_0$ and two perfect matchings $M,M'$ of $G$, it is $\mathrm{NP}$-hard to distinguish between
\[
    d_G(M,M')=2 \qquad\text{and}\qquad d_G(M,M')>2CN^{1-\eps}.
\]
\end{theorem}

\begin{proof}
Given a $3$SAT formula $\varphi$, let $B$ be the $b$-vertex directed graph of Bj\"orklund, Husfeldt, and Khanna~\cite[Proposition~1 and Lemmas~2 and~7]{bjorklund-husfeldt-khanna-2003-approximating-longest-directed-path}.
If $\varphi$ is satisfiable, $B$ admits vertex-disjoint directed paths from $1$ to $2$ and from $3$ to $4$ covering all vertices.
Otherwise no such pair exists even without the covering requirement.
The graph has $\bigO{b}$ arcs. Each clause of the intermediate monotone $1$-in-$3$SAT instance contributes nine constant-size switches, and the construction links the switches and the variable and clause vertices using only linearly many arcs.

For $m\geq5$, join copies $B_1,\ldots,B_m$ of $B$ as in~\cite[proof of Theorem~1]{bjorklund-husfeldt-khanna-2003-approximating-longest-directed-path} (Figure~\ref{fig:chain}).
Apply the construction of Ito, Kakimura, Kamiyama, Kobayashi, and Okamoto~\cite[proof of Theorem~4.2]{ito-kakimura-kamiyama-kobayashi-okamoto-2022-shortest-reconfiguration-perfect-matchings} from Section~\ref{sec:technical-overview} to obtain the bipartite graph $G$.
Each arc $uv$ gives an edge from the exit of the gadget for $u$ to the entrance of the gadget for $v$.
Take $M,M'$ as in Figure~\ref{fig:ito-overview}.

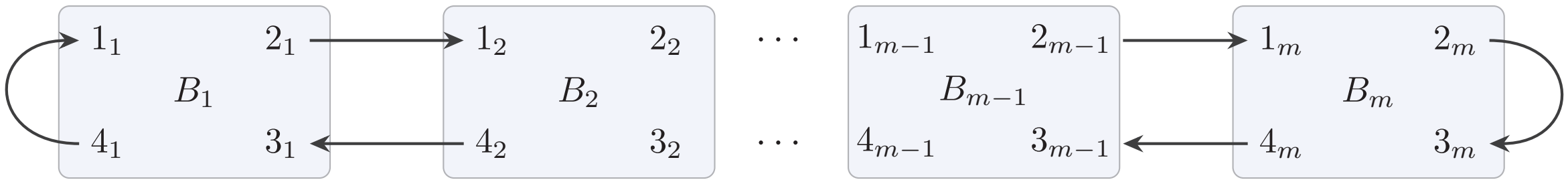
\begin{figure}[htb]
\centering
\definecolor{firstMatching}{cmyk}{1,.59,0,.12}
\begin{tikzpicture}[
    arc/.style={draw=black!90,line width=.8pt,-{Stealth[length=2mm,width=1.7mm]}},
    terminal/.style={font=\small,inner sep=3pt}
]
\foreach \x/\tag/\idx in {0/A/1,3.8/B/2,7.8/C/{m-1},11.6/D/m}{
  \begin{scope}[shift={(\x,0)}]
    \draw[draw=black!35,fill=firstMatching!4,rounded corners=3pt]
      (-1.34,-.85) rectangle (1.34,.85);
    \node[font=\small] at (0,0) {$B_{\idx}$};
    \node[terminal] (a\tag) at (-.86,.51) {$1_{\idx}$};
    \node[terminal] (b\tag) at ( .86,.51) {$2_{\idx}$};
    \node[terminal] (c\tag) at ( .86,-.51) {$3_{\idx}$};
    \node[terminal] (d\tag) at (-.86,-.51) {$4_{\idx}$};
  \end{scope}
}
\draw[arc] (bA)--(aB);
\draw[arc] (dB)--(cA);
\draw[arc] (bC)--(aD);
\draw[arc] (dD)--(cC);
\draw[arc] (dA.west) to[out=180,in=180,looseness=2.35] (aA.west);
\draw[arc] (bD.east) to[out=0,in=0,looseness=2.35] (cD.east);
\foreach \y in {.51,-.51} \node at (5.8,\y) {$\cdots$};
\end{tikzpicture}
\caption{The chain of $m$ copies of $B$. Only the added arcs are shown.}
\label{fig:chain}
\end{figure}

If $\varphi$ is satisfiable, the covering paths and the added arcs form a Hamiltonian cycle.
The corresponding matching $R$ in Figure~\ref{fig:ito-overview} makes $M\triangle R$ and $R\triangle M'$ single cycles.
Since $M\triangle M'$ consists of $mb$ disjoint squares, $d_G(M,M')=2$.

Now let $\varphi$ be unsatisfiable and fix a sequence of flips from $M$ to $M'$.
Suppose a flip visits $B_i$ for the first time and also visits copies on both sides of $B_i$.
Its cycle crosses each of the two cuts immediately before and after $B_i$ exactly twice, since each cut has size two.
Outside $B_i$ this leaves one path on each side, so the two paths inside $B_i$ must each join opposite sides (Figure~\ref{fig:middle-overview}).

The matching still agrees with $M$ throughout $B_i$.
In the orientation of Section~\ref{sec:preliminaries}, the two paths must therefore run from $1_i$ to $2_i$ and from $3_i$ to $4_i$.
They traverse their gadgets in full, since taking the shortcut $6\to3$ would repeat vertex $3$.
Thus they share no gadget, and contracting the gadgets gives the forbidden pair of vertex-disjoint directed paths in $B_i$.
Consequently, only the leftmost and rightmost copies visited by a flip can be new.
All $m$ copies must be visited, as $M$ and $M'$ differ in each, so $d_G(M,M')\geq\lceil m/2\rceil$.

Each gadget contributes eight vertices and eight edges, and each arc contributes one edge.
Applying Lemma~\ref{lem:degree-reduction} preserves the distance and gives a graph of maximum degree at most three whose order $N$ satisfies $24mb\leq N=4|E(G)|-8mb\leq Kmb$ for an absolute constant $K$.
With $m=b^a$ we have
\[
    \frac{m}{N^{1-\eps}}\geq K^{\eps-1}b^{\eps(a+1)-1}.
\]
Since $b\geq4$, we can fix an integer $a>1/\eps-1$ large enough that $m\geq5$, $N\geq N_0$ and the right-hand side exceeds $4C$ for every input.
Thus $m/2>2CN^{1-\eps}$, and the reduction runs in polynomial time since $a$ is fixed.
\end{proof}

Theorem~\ref{thm:main-distance} follows by comparing an upper estimate with $m/2$ or a lower estimate with $2$.
The length of a returned flip sequence is itself an upper estimate.

\section{Inapproximability of the Diameter}
\label{sec:diameter}

Fix $C\geq1$. To prove Theorem~\ref{thm:main-diameter}, we map a $3$SAT formula $\varphi$ to a bipartite graph $G$ and an integer $t$ such that
\[
    D(G)\leq t \quad\text{if $\varphi$ is satisfiable},\qquad
    D(G)>Ct \quad\text{otherwise},.
\]
and $C$ can be taken to be an integer, without loss of generality.

\subsection{The base graph}

\begin{lemma}\label{lem:marked-amplification}
Given a $3$SAT formula $\varphi$, in polynomial time we can either certify its unsatisfiability or construct a bipartite base graph with a matching $S$ of $q$ marked edges and an integer $r\geq2$ such that $q/r>4C$.
The graph admits two perfect matchings, one containing $S$ and one disjoint from $S$, and satisfies the following properties.
\begin{enumerate}[label=\textnormal{(\roman*)},ref=\textnormal{(\roman*)}]
    \item\label{prop:marked-yes} If $\varphi$ is satisfiable, the two matchings can be chosen to be adjacent.
    \item\label{prop:marked-no} If $\varphi$ is unsatisfiable, every simple cycle contains at most $r$ marked edges.
\end{enumerate}
\end{lemma}

\begin{proof}
Let $H$ be the graph on $s\geq3$ vertices obtained from $\varphi$ by Wulf's reduction~\cite[Theorem~22]{wulf-2025-computing-polytope-diameter-even}. Start with the bipartite graph of N\"obel and Steiner~\cite[proof of Theorem~2]{nobel-steiner-2026-complexity-polytope-diameters-perfect}, with marked edges $v^+v^-$ for $v\in V(H)$ and unmarked edges $u^+v^-,v^+u^-$ for $uv\in E(H)$. Choose a rational $0<\eps_0<1/3$ no larger than the constant in Wulf's theorem.
Initially $q=s$ and $r=\lfloor(1-\eps_0)q\rfloor\geq2$.

If $\varphi$ is satisfiable, a Hamiltonian cycle of $H$ gives a perfect matching adjacent to $S$ by matching each $v^+$ to the right copy of its successor. We test in polynomial time whether deleting $S$ leaves a perfect matching and report unsatisfiability if it does not.

If $\varphi$ is unsatisfiable, every closed walk in $H$ visits fewer than $(1-\eps_0)s$ vertices exactly once, counting visits cyclically.
Projecting the unmarked edges of a simple cycle to $H$ in cyclic order gives such a walk.
Each marked edge on the cycle corresponds to a vertex visited exactly once, since the cycle uses both copies consecutively.
This proves~\ref{prop:marked-no}.

In each round, fix $f\in S$ and replace every $uv\in S$ by a fresh copy of the current graph with $f$ deleted.
Identify the endpoints of $f$ with $u,v$ on their respective sides of the bipartition (Figure~\ref{fig:substitution-overview}).
The $q'=q(q-1)$ remaining marked edges in the copies form a matching since none meets an identified vertex. Given perfect matchings $M,M'$ containing and avoiding $S$, respectively, form the new matchings as in Figure~\ref{fig:substitution-matchings}.
\[
\renewcommand{\arraystretch}{1.18}
\begin{array}{l@{\qquad}c@{\qquad}c}
 \text{New matching} & \text{Original graph} & \text{Each copy}\\ \hline
 \text{Contains all marked edges} & M' & M\setminus\{f\}\\
 \text{Avoids all marked edges} & M\setminus S & M'
\end{array}
\]
Each shared vertex is matched in the original graph in the first row and in the copy in the second.
If $M\triangle M'$ is a single cycle $\Gamma$, the new symmetric difference replaces each edge of $S$ in $\Gamma$ by a copy of the path $\Gamma\setminus\{f\}$, preserving~\ref{prop:marked-yes}.

Suppose $\varphi$ is unsatisfiable and consider a simple cycle in the new graph.
If confined to one copy, it uses at most $r\leq r(r-1)$ marked edges.
Otherwise, in each copy whose edges it uses, it follows a single path between the two shared vertices.
Replacing these paths by the original edges gives a simple cycle, so at most $r$ copies are traversed.
Restoring $f$ closes each path into a cycle with at most $r$ marked edges, leaving at most $r-1$ on the path.
Thus~\ref{prop:marked-no} holds with $r'=r(r-1)\geq2$. Since $r'/q'\leq(r/q)^2$, a constant number $j$ of rounds with $(1-\eps_0)^{2^j}<1/(4C)$ suffices.
A round increases the number of vertices per side from $n$ to $n+q(n-1)\leq n^2$, as $q\leq n$.
Thus the base graph has at most $s^{2^j}$ vertices per side and is computable in polynomial time.
\end{proof}

\subsection{The diameter gap}

Let $h$ be the number of vertices per side of the base graph.
Replace each edge of $S$ by a city of $w=(2h-2)q$ towers of height $h$ (Figure~\ref{fig:city-overview}).
The resulting graph $G$ is bipartite, as each ladder is bipartite and the port edges and bottom rungs form an odd path between the original endpoints.
Each ladder has an even number of vertices and only its two port edges leave it.
Hence a perfect matching uses both or neither, as does a cycle.
Since consecutive towers share a port edge, the same holds for all port edges of a city.

\begin{lemma}\label{lem:city-gap}
If $\varphi$ is satisfiable, then $D(G)\leq4h$. Otherwise, $D(G)\geq(2h-2)q/r$.
\end{lemma}

\begin{proof}
We adapt Wulf's argument~\cite[Lemmas~23 and~24]{wulf-2025-computing-polytope-diameter-even}.
For any perfect matching of the base graph containing $S$, obtain its reference matching $R$ in $G$ by replacing $S$ with all port edges and all rungs above the bottom rung in each tower.

If $\varphi$ is satisfiable, choose the matching of the base graph by~\ref{prop:marked-yes} so that it admits an alternating cycle $\Gamma$ through $S$.
Given $M,M'\in\cM(G)$, obtain $\widehat M$ by flipping the cycles of $M\triangle R$ meeting a left vertex of the base graph, and obtain $\widehat M'$ analogously.
Each sequence takes at most $h$ flips since the cycles are vertex-disjoint.
Both matchings now agree with $R$ on every unmarked base edge and the first port edge of each city, hence on all port edges.

By Wulf~\cite[Lemma~10]{wulf-2025-computing-polytope-diameter-even}, in each tower we can transform the restriction of $\widehat M$ into that of $\widehat M'$ by exactly $2h$ passages.
At step $i$, concatenate the $i$th passages in each city, using each shared port edge once, and substitute the resulting paths for the marked edges of $\Gamma$.
This gives a single alternating cycle at every step.
Indeed, the port edges start matched and the adjacent edges of $\Gamma\setminus S$ start unmatched, and each flip reverses the status of all port edges and all edges of $\Gamma\setminus S$.
After $2h$ flips the resulting matching agrees with $\widehat M'$ inside the towers and all unmarked base edges have their original status.
Reversing the flips from $M'$ to $\widehat M'$ gives $d_G(M,M')\leq h+2h+h=4h$.

Suppose $\varphi$ is unsatisfiable.
Set $M'=R$ and obtain $M$ by replacing the two highest rungs in every tower by the vertical sides of its top square.
Consider a sequence of $\ell$ flips from $M$ to $M'$.
If $\ell\geq w$, the bound follows from $w=(2h-2)q$.
Otherwise, each city has a ladder to which no flip is confined.
Its matching changes only by passages on visits to the city, so Wulf~\cite[Lemma~9]{wulf-2025-computing-polytope-diameter-even} gives at least $2h-2$ visits per city.
For any flip visiting a city, replacing each city traversal by its marked edge gives a simple cycle of the base graph.
By~\ref{prop:marked-no} a flip therefore visits at most $r$ cities, whence $\ell r\geq(2h-2)q$.
\end{proof}

\begin{proof}[Proof of Theorem~\ref{thm:main-diameter}]
If Lemma~\ref{lem:marked-amplification} certifies unsatisfiability, take $G$ to be $C+1$ disjoint squares and set $t=1$.
Then $D(G)=C+1$, as each flip changes one square.
Otherwise set $t=4h$.
By Lemma~\ref{lem:city-gap}, $D(G)\leq t$ if $\varphi$ is satisfiable and
\[
    D(G)\geq (2h-2)q/r\geq hq/r>4Ch=Ct
\]
otherwise.
Since $|V(G)|=2h+2qw(h+1)=\bigO{h^4}$, Lemma~\ref{lem:degree-reduction} gives a graph of maximum degree at most three with the same diameter in polynomial time.
Comparing an upper estimate with $Ct$ or a lower estimate with $t$ decides satisfiability.
\end{proof}

\bibliographystyle{plain}
\bibliography{references}

@article{aichholzer-cardinal-huynh-knauer-mutze-steiner-vogtenhuber-2021-flip-distances-between-graph,
  author = {Aichholzer, Oswin and Cardinal, Jean and Huynh, Tony and Knauer, Kolja and M{\"u}tze, Torsten and Steiner, Raphael and Vogtenhuber, Birgit},
  title = {{Flip Distances Between Graph Orientations}},
  journal = {Algorithmica},
  volume = {83},
  number = {1},
  pages = {116--143},
  year = {2021},
  doi = {10.1007/s00453-020-00751-1},
  url = {https://link.springer.com/article/10.1007/s00453-020-00751-1}
}

@misc{anthropic-2026-subexponential-time-algorithm-3-sat,
  author = {{Anthropic}},
  title = {{A $2^{o(n)}$ Time Algorithm for 3-SAT}},
  year = {2026},
  howpublished = {\href{https://hexagonmath.org/2610.00577v1}{Hexagon preprint 2610.00577v1}},
  url = {https://hexagonmath.org/2610.00577v1}
}

@article{arbelaez-mehta-osullivan-quesada-2018-constraint-based-parallel-local,
  author = {Arbelaez, Alejandro and Mehta, Deepak and O'Sullivan, Barry and Quesada, Luis},
  title = {{A constraint-based parallel local search for the edge-disjoint rooted distance-constrained minimum spanning tree problem}},
  journal = {Journal of Heuristics},
  volume = {24},
  number = {3},
  pages = {359--394},
  year = {2018},
  doi = {10.1007/s10732-017-9342-0}
}

@article{bampis-giannakos-karzanov-manoussakis-milis-2000-perfect-matching-general-vs,
  author = {Bampis, E. and Giannakos, A. and Karzanov, A. and Manoussakis, Y. and Milis, I.},
  title = {{Perfect matching in general vs. cubic graphs: a note on the planar and bipartite cases}},
  journal = {RAIRO. Theoretical Informatics and Applications},
  volume = {34},
  number = {2},
  pages = {87--97},
  year = {2000},
  url = {https://www.numdam.org/item/ITA_2000__34_2_87_0/}
}

@techreport{bjorklund-husfeldt-khanna-2003-approximating-longest-directed-path,
  author = {Bj{\"o}rklund, Andreas and Husfeldt, Thore and Khanna, Sanjeev},
  title = {{Approximating Longest Directed Path}},
  institution = {Electronic Colloquium on Computational Complexity},
  type = {Report},
  number = {TR03-032},
  year = {2003},
  url = {https://eccc.weizmann.ac.il/report/2003/032/},
  note = {Theorem and lemma numbers in the text refer to this report. Conference version: Approximating Longest Directed Paths and Cycles, ICALP 2004}
}

@article{cardinal-steiner-2025-inapproximability-shortest-paths-perfect,
  author = {Cardinal, Jean and Steiner, Raphael},
  title = {{Inapproximability of shortest paths on perfect matching polytopes}},
  journal = {Mathematical Programming},
  volume = {210},
  pages = {147--163},
  year = {2025},
  doi = {10.1007/s10107-023-02025-4},
  archivePrefix = {arXiv},
  eprint = {2210.14608},
  primaryClass = {math.OC},
  url = {https://link.springer.com/article/10.1007/s10107-023-02025-4}
}

@article{chvatal-1975-certain-polytopes-associated-graphs,
  author = {Chv{\'a}tal, V.},
  title = {{On certain polytopes associated with graphs}},
  journal = {Journal of Combinatorial Theory, Series B},
  volume = {18},
  number = {2},
  pages = {138--154},
  year = {1975},
  doi = {10.1016/0095-8956(75)90041-6}
}

@incollection{clausen-hansen-1980-finding-k-edge-disjoint,
  author = {Clausen, Jens and Hansen, Lone Aalekj{\ae}r},
  title = {{Finding k edge-disjoint spanning trees of minimum total weight in a network: An application of matroid theory}},
  booktitle = {Combinatorial Optimization II},
  pages = {88--101},
  publisher = {Springer Berlin Heidelberg},
  year = {1980},
  isbn = {9783642008030},
  doi = {10.1007/bfb0120910}
}

@article{edmonds-1965-lehmans-switching-game-theorem,
  author = {Edmonds, Jack},
  title = {{Lehman's Switching Game and a Theorem of Tutte and Nash-Williams}},
  journal = {Journal of Research of the National Bureau of Standards Section B Mathematics and Mathematical Physics},
  volume = {69B},
  number = {1 and 2},
  pages = {73--77},
  year = {1965},
  doi = {10.6028/jres.069b.005}
}

@article{frieze-teng-1994-complexity-computing-diameter-polytope,
  author = {Frieze, Alan M. and Teng, Shang-Hua},
  title = {{On the complexity of computing the diameter of a polytope}},
  journal = {Computational Complexity},
  volume = {4},
  number = {3},
  pages = {207--219},
  year = {1994},
  doi = {10.1007/BF01206636},
  url = {https://doi.org/10.1007/BF01206636}
}

@inproceedings{goswami-livanos-manurangsi-merino-park-srinivasan-2027-power-sampling-finding-far,
  author = {Goswami, Mayank and Livanos, Vasilis and Manurangsi, Pasin and Merino, Arturo and Park, GiBeom and Srinivasan, Adarsh},
  title = {{The Power of Sampling for Finding Far-Apart Bases in Matroids}},
  booktitle = {Proceedings of the 2027 Annual ACM-SIAM Symposium on Discrete Algorithms (SODA)},
  publisher = {Society for Industrial and Applied Mathematics},
  year = {2027},
  archivePrefix = {arXiv},
  eprint = {2611.27934v1},
  url = {https://arxiv.org/abs/2611.27934v1},
  note = {Forthcoming in SODA 2027}
}

@inproceedings{hanaka-kobayashi-kurita-otachi-2021-finding-diverse-trees-paths,
  author = {Hanaka, Tesshu and Kobayashi, Yasuaki and Kurita, Kazuhiro and Otachi, Yota},
  title = {{Finding Diverse Trees, Paths, and More}},
  booktitle = {Proceedings of the AAAI Conference on Artificial Intelligence},
  volume = {35},
  pages = {3778--3786},
  publisher = {Association for the Advancement of Artificial Intelligence (AAAI)},
  year = {2021},
  doi = {10.1609/aaai.v35i5.16495}
}

@article{ito-kakimura-kamiyama-kobayashi-okamoto-2022-shortest-reconfiguration-perfect-matchings,
  author = {Ito, Takehiro and Kakimura, Naonori and Kamiyama, Naoyuki and Kobayashi, Yusuke and Okamoto, Yoshio},
  title = {{Shortest Reconfiguration of Perfect Matchings via Alternating Cycles}},
  journal = {SIAM Journal on Discrete Mathematics},
  volume = {36},
  number = {2},
  pages = {1102--1123},
  year = {2022},
  doi = {10.1137/20M1364370},
  archivePrefix = {arXiv},
  eprint = {1907.01700},
  primaryClass = {cs.DS},
  url = {https://epubs.siam.org/doi/10.1137/20M1364370}
}

@inproceedings{krarup-1975-peripatetic-salesman-some-related,
  author = {Krarup, Jakob},
  editor = {Roy, Bernard},
  title = {{The Peripatetic Salesman and Some Related Unsolved Problems}},
  booktitle = {Combinatorial Programming: Methods and Applications},
  series = {NATO Advanced Study Institutes Series C},
  volume = {19},
  pages = {173--178},
  publisher = {D. Reidel},
  year = {1975},
  isbn = {9789401175593},
  doi = {10.1007/978-94-011-7557-9_8}
}

@article{nobel-steiner-2026-complexity-polytope-diameters-perfect,
  author = {N{\"o}bel, Christian and Steiner, Raphael},
  title = {{Complexity of polytope diameters via perfect matchings}},
  journal = {Mathematical Programming},
  year = {2026},
  doi = {10.1007/s10107-026-02324-6},
  archivePrefix = {arXiv},
  eprint = {2404.04158},
  primaryClass = {math.OC},
  url = {https://link.springer.com/article/10.1007/s10107-026-02324-6},
  note = {Published online 19 February 2026}
}

@misc{openai-2026-exponential-time-hypothesis-false,
  author = {{OpenAI}},
  title = {{The Exponential Time Hypothesis is False}},
  year = {2026},
  howpublished = {\href{https://github.com/openai/math/blob/main/preprints/The-Exponential-Time-Hypothesis-is-False-October-25-2026/paper.pdf}{OpenAI Math Release preprint}},
  url = {https://github.com/openai/math/blob/main/preprints/The-Exponential-Time-Hypothesis-is-False-October-25-2026/paper.pdf}
}

@article{rispoli-cosares-1998-bound-4-diameter-symmetric-traveling,
  author = {Rispoli, Fred J. and Cosares, Steven},
  title = {{A Bound of 4 for the Diameter of the Symmetric Traveling Salesman Polytope}},
  journal = {SIAM Journal on Discrete Mathematics},
  volume = {11},
  number = {3},
  pages = {373--380},
  year = {1998},
  doi = {10.1137/S0895480196312462},
  url = {https://doi.org/10.1137/S0895480196312462}
}

@article{roskind-tarjan-1985-note-finding-minimum-cost,
  author = {Roskind, James and Tarjan, Robert E.},
  title = {{A Note on Finding Minimum-Cost Edge-Disjoint Spanning Trees}},
  journal = {Mathematics of Operations Research},
  volume = {10},
  number = {4},
  pages = {701--708},
  year = {1985},
  doi = {10.1287/moor.10.4.701}
}

@inproceedings{sanita-2018-diameter-fractional-matching-polytope,
  author = {Sanit{\`a}, Laura},
  title = {{The Diameter of the Fractional Matching Polytope and Its Hardness Implications}},
  booktitle = {2018 IEEE 59th Annual Symposium on Foundations of Computer Science (FOCS)},
  pages = {910--921},
  publisher = {IEEE},
  year = {2018},
  doi = {10.1109/focs.2018.00090}
}

@inproceedings{wulf-2025-computing-polytope-diameter-even,
  author = {Wulf, Lasse},
  title = {{Computing the Polytope Diameter is Even Harder than NP-hard (Already for Perfect Matchings)}},
  booktitle = {2025 IEEE 66th Annual Symposium on Foundations of Computer Science (FOCS)},
  pages = {531--551},
  publisher = {IEEE},
  year = {2025},
  doi = {10.1109/focs63196.2025.00029},
  archivePrefix = {arXiv},
  eprint = {2502.16398v3},
  primaryClass = {cs.CC},
  version = {3},
  url = {https://arxiv.org/abs/2502.16398v3},
  note = {Theorem and lemma numbers refer to the full version, arXiv:2502.16398v3}
}

\end{document}